\documentclass[
  amsmath,amssymb,
  reprint,
  superscriptaddress,
  aps,prd,
  nofootinbib
]{revtex4-2}

\usepackage[english]{babel}
\usepackage[utf8]{inputenc}
\usepackage[T1]{fontenc}

\usepackage[normalem]{ulem}
\usepackage[dvipsnames,table]{xcolor}
\usepackage[makeroom]{cancel}

\usepackage{graphicx}
\usepackage{float}
\usepackage{dcolumn}
\usepackage{mathrsfs}
\usepackage{slashed}
\usepackage{bm}
\usepackage{enumitem}
\usepackage{multirow}

\usepackage{hyperref}
\hypersetup{
  colorlinks=true,
  linkcolor=blue,   
  citecolor=blue,   
  urlcolor=blue     
}

\usepackage{microtype}
\usepackage{booktabs}
\usepackage{array}
\usepackage{tabularx}
\usepackage{arydshln}

\usepackage[detect-all]{siunitx}
\usepackage{tikz}
\usepackage[compat=1.1.0]{tikz-feynman}
\usetikzlibrary{arrows,decorations.markings,shapes.misc}

\tikzset{
    baryon/.style={
        thick,
        postaction={decorate},
        decoration={
            markings,
            mark=at position 0.55 with {\arrow{>}}
        }
    },
    meson/.style={thick,dashed},
    strong vertex/.style={
        circle,fill=black,inner sep=1.7pt
    },
    bnv vertex/.style={
        cross out,draw=black,thick,
        minimum size=6pt,inner sep=0pt
    }
}

\newcommand{\cC}{\mathcal{C}}

\newcommand{\skalek}[4]{%
  \begin{equation}\label{#3}
    \scalebox{#1}{$\displaystyle
      \begin{alignedat}{#2}
        #4
      \end{alignedat}
    $}%
  \end{equation}%
}

\newcommand{\mev}{\mathrm{MeV}}
\newcommand{\gev}{\mathrm{GeV}}
\newcommand{\tev}{\mathrm{TeV}}

\newcommand{\hermc}{\text{h.c.}}
\newcommand{\eminus}{{\vcenter{\hbox{\scalebox{0.6}[1]{$ - $}}}}}	
\newcommand{\rep}[1]{\mathbf{#1}}

\newcommand{\sscript}[1]{{\scriptscriptstyle \mathrm{#1}}}

\newcommand{\SU}{\mathrm{SU}}

\newcommand{\stack}[1]{\begin{tabular}[c]{@{}c@{}}#1\end{tabular}}

\begin{document}

\title{Hyperon Decays and Strangeness Sectors of \texorpdfstring{$\boldsymbol{|\Delta B|=2}$}{|Delta B|=2} Interactions}

\author{Arnau Bas i Beneito}
\email{arnau.bas@unimelb.edu.au}
\affiliation{Institut de F\'isica Corpuscular (IFIC), CSIC-Universitat de Val\`encia, Parc Cient\'ific UV, c/ Catedr\'atico Jos\'e Beltr\'an, 2, E-46980 Paterna (Val\`encia), Spain}
\affiliation{ARC Centre of Excellence for Dark Matter Particle Physics, School of Physics, The University of Melbourne, Victoria 3010, Australia
}

\author{Svjetlana Fajfer}
\email{svjetlana.fajfer@ijs.si}
\affiliation{Department of Physics, University of Ljubljana, Jadranska 19, 1000 Ljubljana, Slovenia}
\affiliation{Jo\v zef Stefan Institute, Jamova 39, 1000 Ljubljana, Slovenia}

\author{Ajdin Palavri\'c}
\email{ajdin.palavric@ific.uv.es}
\affiliation{Institut de F\'isica Corpuscular (IFIC), CSIC-Universitat de Val\`encia, Parc Cient\'ific UV, c/ Catedr\'atico Jos\'e Beltr\'an, 2, E-46980 Paterna (Val\`encia), Spain}

\author{Alexey A. Petrov}
\email{apetrov@sc.edu}
\affiliation{Department of Physics and Astronomy, University of South Carolina, Columbia, South Carolina 29208, USA}

\begin{abstract}
Processes that change baryon number by two units are currently best constrained by neutron--antineutron oscillation and by dinucleon decays into two pseudoscalar mesons. We propose extending these searches to hyperon decays into an antibaryon and a pseudoscalar meson, and to this end organize the $|\Delta B|=2$ operators of the effective Lagrangian into sectors according to their strangeness. The CLAS search for $\Lambda\to\bar p\pi^+$ bounds the $\Lambda-\bar\Lambda$ mixing mass parameter at the level of $10^{\eminus18}\,\gev$, which can be compared with the dedicated BESIII search. In the sectors with one to three strange quarks, the constraints from dinucleon decays remain stronger than those from hyperon decays by at least eleven orders of magnitude. For operators with four strange quarks, however, the existing dinucleon bounds arise only at second order in the weak interaction, so that a sensitivity to the branching ratio of $\Xi^0\to\bar\Lambda\pi^0$ of order $10^{\eminus8}$ would be competitive with them. Finally, searches for dinucleon decays into one or three kaons could improve the bounds on every coupling with one, three or four strange quarks by five to ten orders of magnitude.
\end{abstract}

\maketitle

\section{Introduction}
\label{sec:intro}
In the Standard Model (SM), baryon number is an accidental global symmetry, conserved to all orders in perturbation theory but violated by nonperturbative electroweak effects~\cite{tHooft:1976rip}. Its violation is essential to dynamical explanations of the baryon asymmetry~\cite{Sakharov:1967dj} and can arise perturbatively in extensions of the SM~\cite{Barbier:2004ez,Weinberg:1979sa}. 
Among baryon-number-violating (BNV) processes, those that change baryon number by two units, $|\Delta B|=2$, are of particular interest. They violate $B-L$, which is conserved by the nonperturbative effects of the SM, may be allowed even when a residual symmetry forbids proton decay~\cite{Arnold:2012sd,Mohapatra:1980qe}, and can arise in scenarios of baryogenesis below the electroweak scale~\cite{Babu:2006xc,Fridell:2021gag,Babu:2012vc}. In the absence of new light states, they are described at hadronic energies by six-quark operators of mass dimension nine, whose rates scale as $\Lambda_{\sscript{BNV}}^{\eminus10}$ with the scale $\Lambda_{\sscript{BNV}}$ of the underlying dynamics~\cite{Rao:1982gt,Caswell:1982qs}.

The most stringent tests of $|\Delta B|=2$ interactions come from neutron--antineutron oscillation~\cite{Phillips:2014fgb}, searched for with free neutrons~\cite{Baldo-Ceolin:1994hzw} and with neutrons bound in nuclei~\cite{Super-Kamiokande:2020bov}, and from dinucleon decays into mesons~\cite{Super-Kamiokande:2015jbb,Super-Kamiokande:2014hie}. Together, these searches probe $\Lambda_{\sscript{BNV}}$ at the level of $10^3\,\tev$~\cite{iBeneito:2025mfq,BasiBeneito:2026feb}, a reach that next-generation experiments are expected to extend~\cite{Addazi:2020nlz,DUNE:2020ypp,Hyper-Kamiokande:2018ofw}. In all of them, however, the initial state consists of nucleons, so that the underlying operators are tested mainly in their up- and down-quark components. Operators involving strange quarks contribute to dinucleon processes with kaonic final states or through virtual weak transitions. In contrast, searches with strange baryons in the initial state are restricted to the $\Lambda$~\cite{McCracken:2015coa,BESIII:2024gcd}, and those involving heavier quarks to decays of $B$ mesons into two baryons~\cite{Bellis:2025BNV,Bellis:2025LP}.

In this work, we address these questions by classifying $|\Delta B|=2$ interactions according to their strangeness content. Charge conservation requires every operator to contain exactly two up quarks, so that its flavor is fixed by the number of strange quarks among the remaining four. This number organizes the interactions into five strangeness sectors, $|\Delta S|=0,\dots,4$, which involve distinct hadronic couplings and are connected only through the weak interaction~\cite{iBeneito:2025mfq,BasiBeneito:2026feb}. Existing searches directly probe the sectors with up to two strange quarks, whereas the other two are reached only through virtual weak transitions: no search targets final states with three kaons, and dinucleon decay into four kaons is kinematically forbidden.

To access these sectors at tree level, we study $|\Delta B|=2$ hyperon decays into an antibaryon and a light meson, such as $\Lambda\to\bar p\pi^+$, which reach up to four units of strangeness in $\Xi$ and $\Omega^{\eminus}$ decays. We analyze them systematically across all strangeness sectors at leading order in baryon chiral perturbation theory (B$\chi$PT). For neutral hyperons, the same final state also arises through oscillation into the antihyperon, followed by its ordinary weak decay. Since hyperons decay only through the weak interaction, this two-step mechanism dominates by many orders of magnitude, and searches for such decays effectively test hyperon--antihyperon oscillation. Decays of charged hyperons, by contrast, probe the BNV couplings directly.

Comparing the constraints from dinucleon decays with those from hyperon decays, we find that the sector with four strange quarks is singled out. In the other sectors, dinucleon processes remain far more sensitive even when they require a weak transition. In this sector, they enter only at second order in the weak interaction, and the oscillation-induced decay $\Xi^0\to\bar\Lambda\pi^0$ becomes competitive with existing dinucleon bounds. Extending the comparison to all couplings of the effective Lagrangian, we further find that dinucleon decays into final states with one or three kaons, which have not been searched for, would provide the leading probe of every coupling with one, three or four strange quarks.

The paper is organized as follows. In Sec.~\ref{sec:strange_ladder}, we introduce the strangeness sectors and assign the existing searches to them. In Sec.~\ref{sec:hyperon_decays}, we classify the $|\Delta B|=2$ hyperon decays and derive their amplitudes and widths. In Sec.~\ref{sec:pheno}, we analyze their phenomenology sector by sector and compare it with that of nuclear probes. In Sec.~\ref{sec:coverage}, we extend this comparison to all couplings, identifying for each the observable that constrains it most strongly and the unsearched channels that would improve the bound. We summarize our results in Sec.~\ref{sec:conc}. Appendix~\ref{app:one-meson-rank} discusses the sum rules among the one-meson couplings.

\section{Strangeness Sectors of \texorpdfstring{$\boldsymbol{|\Delta B|=2}$}{|Delta B|=2}}
\label{sec:strange_ladder}
The sensitivity of current searches for $|\Delta B|=2$ interactions rests almost entirely on nucleons. Neutron--antineutron oscillations and dinucleon decay constrain the relevant couplings at a level corresponding to new-physics scales of order $10^3\,\tev$~\cite{iBeneito:2025mfq,BasiBeneito:2026feb}, whereas searches involving strange baryons have so far been limited to the $\Lambda$ and are considerably less sensitive~\cite{McCracken:2015coa,BESIII:2024gcd}. Since nucleons contain no valence strange quarks, in the absence of weak interactions, interactions involving strange quarks contribute to dinucleon processes only through kaons in the final state of nuclear decays.

This raises the question of which couplings of the effective Lagrangian each observable constrains, and hence which observables can be meaningfully compared. The answer is determined by the flavor content of the six-quark operators. In this section, we show that electric charge conservation organizes these operators into five strangeness sectors, which, for a generic flavor structure, are mutually independent up to weak interactions, and we identify the observables that probe each of them.

\subsection{Charge Conservation and Selection Rule}
\label{sec:selection}
At energies below the electroweak scale, the leading purely hadronic $|\Delta B|=2$ interactions are described by dimension-nine operators built from six quark fields~\cite{BasiBeneito:2026feb,Liao:2020jmn,Li:2020tsi,Buchoff:2015qwa},
\begin{equation}\label{eq:L9}
\mathcal{L}^{(9)}_{|\Delta B|=2}\supset\sum_a \cC_a(\mu)\,\mathcal{O}^{(9)}_a(\mu)+\hermc\,,
\qquad 
\cC_a=\frac{c_a}{\Lambda_{\sscript{BNV}}^5}\,,
\end{equation}
where the index $a$ labels the flavor, color and Lorentz structures. Each operator in Eq.~\eqref{eq:L9} annihilates six quarks, lowering baryon number by two units, while its Hermitian conjugate describes the opposite transition with $\Delta B=+2$, and it therefore suffices to consider the former. Below the charm threshold, the quark fields are restricted to $q\in\{u,d,s\}$. Let $n_u$, $n_d$ and $n_s$ denote the numbers of up, down and strange quarks annihilated by the operator, with $n_u+n_d+n_s=6$. Since the operators contain no leptons, electric-charge conservation requires these six quarks to be neutral in total,
\skalek{0.97}{2}{eq:selection}{
\frac23\,n_u-\frac13\,(n_d+n_s)=0
\quad\Longrightarrow\quad
n_u=2\,,\quad n_d+n_s=4\,.
}
Every six-quark $|\Delta B|=2$ operator therefore contains exactly two up quarks, while the remaining four quarks are shared between the down and strange flavors. Since each annihilated strange quark raises the strangeness of the hadronic system by one unit, the strangeness change of any transition induced by the operator is fixed by its strange-quark content,
\begin{equation}
\Delta S=-\frac{n_s}{2}\,\Delta B\,,
\qquad 
n_s\in\{0,1,2,3,4\}\,,
\label{eq:sectors}
\end{equation}
which holds for the operator and its Hermitian conjugate alike. In particular, a single six-quark interaction can change strangeness by at most four units.\footnote{Larger strangeness changes require either operators of dimension twelve or higher, which contain additional quark--antiquark pairs and are suppressed by further powers of $\Lambda_{\sscript{BNV}}$, or additional weak interactions. An example is the kinematically allowed decay $\Omega^-\to\bar\Xi^0\pi^-$, with $|\Delta S|=5$.} Charge conservation also fixes the change in the third component of isospin. Using the Gell-Mann--Nishijima relation $Q=I_3+(B+S)/2$~\cite{Nakano:1953zz,Gell-Mann:1956iqa}, one finds $\Delta I_3=-(\Delta B+\Delta S)/2$, which for $\Delta B=-2$ gives
\begin{equation}\label{eq:I3}
\Delta I_3=1-\frac{n_s}{2}\,.
\end{equation}

We refer to the set of operators with a given $n_s$ as the strangeness sector $|\Delta S|=n_s$. For $n_s=0,\ldots,4$, the flavor content is $u^2d^{4-n_s}s^{n_s}$, with the corresponding $\Delta I_3$ given by Eq.~\eqref{eq:I3}. The $|\Delta S|=0$ sector contains the operators responsible for neutron--antineutron oscillations, while the $|\Delta S|=4$ sector is its image under $\mathrm{U}$-spin, $d\leftrightarrow s$. Together, the five sectors form a ladder from non-strange interactions probed by nucleons to interactions involving four strange quarks.

\subsection{Independence of the Sectors}
\label{sec:independence}
Since strangeness is conserved by QCD and QED for arbitrary quark masses and changed only by the weak interaction, matching the effective Lagrangian of Eq.~\eqref{eq:L9} onto the one with hadronic degrees of freedom preserves the strangeness sector of each operator. Operators in the Lagrangian can be organized according to their transformation under $\SU(3)_{\sscript R}\times\SU(3)_{\sscript L}$. In B$\chi$PT, each irreducible representation $R$ is realized by baryon bilinears built from the octet baryon field $B$ and the meson field $\xi=\exp(i\pi/f_\pi)$, combined such that they transform covariantly under chiral rotations~\cite{BasiBeneito:2026feb,Callan:1969sn,Bijnens:2017xrz}. This yields
\begin{equation}\label{eq:Lcompact}
\mathcal{L}^{|\Delta B|=2}_{\rm B\chi PT}=\sum_{R}\sum_{r}\alpha_r\,[\cC_R]_{I}\,\mathfrak{B}_r^{I}[B,\xi]+\hermc\,,
\end{equation}
where $B$ denotes the $3\times3$ matrix of the octet baryon fields and $\pi$ the corresponding matrix of the pseudoscalar meson fields, in the conventions of Ref.~\cite{BasiBeneito:2026feb}. Here, $\cC_R$ collects the Wilson coefficients of Eq.~\eqref{eq:L9} that belong to the representation $R$, with $I$ the corresponding flavor index, $\mathfrak{B}_r^{I}$ is a baryon bilinear in the conjugate representation, so that each term is a chiral singlet, and $\alpha_r$ are low-energy constants (LECs) of mass dimension six, one for each independent bilinear $r$.

To track how the flavor structure of the coefficients carries over to hadronic couplings, we treat $\cC_R$ as a spurion: we assign it the chiral transformation of $R$, so that Eq.~\eqref{eq:Lcompact} is formally invariant, while the physical symmetry breaking resides in the fixed values of the coefficients. In particular, the Lagrangian is invariant under the strangeness rotations contained in $\SU(3)_{\sscript V}$ when $\cC_R$ is rotated accordingly. A component of $\cC_R$ with $n_s$ strange indices therefore multiplies only those terms whose fields change strangeness by $n_s$ units, at every order in the meson fields. For phenomenological applications, we expand $\xi=1+i\pi/f_\pi+\mathcal{O}(\pi^2)$, which generates terms with an increasing number of mesons. Up to first order, this yields
\skalek{0.90}{2}{eq:LBchPT}{
\mathcal{L}^{|\Delta B|=2}_{\rm B\chi PT}\supset\sum_{i\le j}C_{ij}\,\big(\bar B_i^cB_j\big)+\frac{1}{f_\pi}\sum_{i\le j}\sum_h C^h_{ij}\,\big(\bar B_i^cB_j\big)\,\pi_h+ \hermc\,,}
where the pseudoscalar meson fields $\pi_h$ and the octet baryon fields $B_i$ are the entries of the matrices $\pi$ and $B$ introduced below Eq.~\eqref{eq:Lcompact}, with $\pi_h\in\{\pi^{\pm,0},K^\pm,K^0,\bar K^0,\eta\}$ and $B_i\in\{p,n,\Lambda, \Sigma^{\pm,0}, \Xi^{0,\eminus} \}$, each field being labeled by the particle it annihilates. Moreover, $\bar B^c\equiv B^\intercal C$, and since $\bar B_i^cB_j=\bar B_j^cB_i$, each pair of octet fields appears once in the sums, with $C_{ij}=C_{ji}$ and $C^h_{ij}=C^h_{ji}$, $f_\pi\simeq130.4\,\mev$ is the pion decay constant. The zero-meson coefficients $C_{ij}$ describe baryon--antibaryon transitions without mesons and include the mass-mixing parameters of neutral baryons, such as $\delta m_n=2|C_{nn}|$ for neutron--antineutron oscillations~\cite{iBeneito:2025mfq,BasiBeneito:2026feb}. The one-meson coefficients $C^h_{ij}$ describe local couplings of a baryon pair to a single meson. Each of these coefficients is a linear combination of the Wilson coefficients, weighted by the LECs,
\begin{equation}\label{eq:matching}
C_{ij}=\sum_{R,r}\alpha_r\,\big[T_r\,\cC_R\big]_{ij}\,,
\qquad
C^h_{ij}=\sum_{R,r}\alpha_r\,\big[T^{h}_r\,\cC_R\big]_{ij}\,,
\end{equation}
where $T_r$ and $T^{h}_r$ are tensors of pure flavor factors that contract the flavor index of the spurion $\cC_R$ and project onto the baryon pair $(i,j)$ and, for the one-meson terms, onto the meson $\pi_h$.

\begin{table*}[t]
\centering
\renewcommand{\arraystretch}{1.35}
\setlength{\tabcolsep}{12pt}
\begin{tabular}{ccccccc}
\toprule
$\boldsymbol{|\Delta S|}$ & \textbf{Flavor} & $\boldsymbol{\Delta I_3}$ & \stack{\textbf{Zero-meson}\\\textbf{coefficients}} & \stack{\textbf{One-meson}\\\textbf{structures}} & \textbf{Oscillation} & \stack{\textbf{Dinucleon}\\\textbf{decay}}\\
\midrule
0 & $u^2d^4$ & $+1$ & $C_{nn}$ & 7 & $n$--$\bar n$ & $NN\to\pi\pi$
\\[4pt]
1 & $u^2d^3s$ & $+\tfrac12$ & $C_{n\Lambda},\ C_{n\Sigma^0},\ C_{p\Sigma^-}$ & 21 & -- & $NN\to\pi K$
\\[3pt]
\noalign{\vskip 0pt}
\cdashline{1-7}[.4pt/2pt]
\noalign{\vskip 0pt}
2 & $u^2d^2s^2$ & $0$ & \stack{$C_{n\Xi^0},\ C_{p\Xi^-},\ C_{\Lambda\Lambda},$\\ $C_{\Lambda\Sigma^0},\ C_{\Sigma^0\Sigma^0},\ C_{\Sigma^+\Sigma^-}$} & 30 & $\Lambda$--$\bar\Lambda$ & $NN\to KK$
\\[4pt]
\noalign{\vskip 2pt}
\cdashline{1-7}[.4pt/2pt]
\noalign{\vskip 3pt}
3 & $u^2ds^3$ & $-\tfrac12$ & $C_{\Lambda\Xi^0},\ C_{\Sigma^0\Xi^0},\ C_{\Sigma^+\Xi^-}$ & 21 & -- & $NN\to KKK$
\\[4pt]
4 & $u^2s^4$ & $-1$ & $C_{\Xi^0\Xi^0}$ & 7 & $\Xi^0$--$\bar\Xi^0$ & --
\\
\bottomrule
\end{tabular}
\caption{Strangeness sectors of $|\Delta B|=2$ interactions. For each sector we list the flavor content of the six-quark operators, the isospin change of Eq.~\eqref{eq:I3} for $\Delta B=-2$, the zero-meson coefficients, the number of one-meson flavor structures, and the neutral-baryon oscillations and dinucleon decays that probe the sector at first order in the $|\Delta B|=2$ interaction and in the absence of weak interactions. A dash indicates that no process of the given class exists in the sector.}
\label{tab:strange_sectors}
\end{table*}

Since Eq.~\eqref{eq:Lcompact} conserves strangeness, the projections in Eq.~\eqref{eq:matching} select spurion components of a single sector. Each hadronic coefficient therefore belongs to the sector fixed by the strangeness of the fields it multiplies,
\begin{equation}\label{eq:sector_rule}
n_s=-\big(S_i+S_j+S_h\big)\,,
\end{equation}
where $S_i$, $S_j$ and $S_h$ denote the strangeness of the baryons and of the meson annihilated by the corresponding fields, with $S_h=0$ for the zero-meson coefficients. For instance, $C_{nn}$ belongs to $|\Delta S|=0$, $C_{n\Lambda}$ and $C^{\pi^-}_{\Lambda p}$ to $|\Delta S|=1$, and $C_{\Xi^0\Xi^0}$ to $|\Delta S|=4$. 

As shown in Ref.~\cite{BasiBeneito:2026feb}, charge conservation allows 14 zero-meson and 88 one-meson flavor structures. The former are distributed as $1,3,6,3,1$ over the sectors $|\Delta S|=0,\ldots,4$, as listed in Table~\ref{tab:strange_sectors}, and 86 of the latter as $7,21,30,21,7$.\footnote{The remaining two structures, $(\bar n^c n)K^0$ and $(\bar\Xi^{0c}\Xi^0)\bar K^0$, would correspond to $n_s=-1$ and $n_s=5$ and are therefore forbidden by Eq.~\eqref{eq:sectors}.} Both distributions are symmetric under $\mathrm U$-spin, which maps the sector $|\Delta S|=n_s$ onto $|\Delta S|=4-n_s$. These numbers count candidate flavor structures, since chiral symmetry and the flavor structure of a given operator may correlate some of the coefficients or remove them altogether~\cite{BasiBeneito:2026feb}.

Coefficients in different sectors share the same LECs, but they are proportional to different flavor components of the spurions $\cC_R$. At first order in the $|\Delta B|=2$ interaction and in the absence of weak interactions, every observable therefore probes the coefficients of a single sector, and the parameter space of $|\Delta B|=2$ interactions is block-diagonal in strangeness. The block-diagonal structure rests on two conditions:

\vspace{0.10cm}
\noindent
(i) \textit{Weak interactions.} Weak $\Delta S=\pm1$ transitions connect the sectors, and their effect depends on whether they occur inside an amplitude or after it. A virtual weak transition, such as a $\Lambda-n$ conversion on an internal baryon line, suppresses the amplitude by a factor $\varepsilon_\sscript{W}\sim G_\sscript{F}f_\pi^2\sim10^{\eminus7}$ relative to a strong vertex. A coefficient in the sector $|\Delta S|=n$ therefore contributes to an observable of the sector $|\Delta S|=m$ only with a suppression $\varepsilon_\sscript{W}^{\,|n-m|}$, one power for each unit of strangeness that has to be bridged. A real weak decay of a long-lived particle in the final state, in contrast, proceeds with a branching fraction of order one and implies no suppression.

\vspace{0.10cm}
\noindent
(ii) \textit{Flavor structure.} The independence of the sectors assumes that the flavor components of the Wilson coefficients are independent parameters, as is the case for a generic ultraviolet completion. Relations among these components, as imposed for instance by a flavor symmetry of the ultraviolet theory~\cite{Beneito:2025fzf,Greljo:2025mwj,Moreno-Sanchez:2025bzz,Palavric:2024gvu,Greljo:2023adz,Durieux:2012gj,Nikolidakis:2007fc}, correlate the sectors and allow bounds to be transferred from one sector to another without weak suppression. Conversely, flavor structures that favor heavier quarks, such as couplings that scale with the quark masses, enhance the higher sectors relative to the non-strange one.

\subsection{Existing Probes across the Sectors}
\label{sec:existing_probes}
Table~\ref{tab:strange_sectors} shows how the two classes of observables that dominate current constraints, dinucleon decay and neutral-baryon oscillations, are distributed over the sectors. The selection rule of Eq.~\eqref{eq:sectors} determines which class can access which sector, and the two classes cover the sectors in markedly different ways.

In dinucleon decay, an operator from the sector $|\Delta S|=n_s$ annihilates two nucleons into a purely mesonic final state with strangeness $+n_s$. Since the lightest mesons with positive strangeness are the kaons, the final state contains at least $n_s$ kaons, and the decay is kinematically allowed only if $n_s\,m_K<2m_N$. With $3\,m_K\simeq1.48\,\gev$ and $2\,m_N\simeq1.88\,\gev$, the sectors $|\Delta S|\le3$ induce dinucleon decay at tree level, whereas $4\,m_K\simeq 1.98\, \gev$ places the sector $|\Delta S|=4$ beyond reach. Nuclear binding only lowers the available energy, and Fermi motion adds far too little to compensate. This sector is also kinematically inaccessible in a three-nucleon decay: the lightest final state containing a baryon and four kaons has mass $m_N+4\,m_K>3\,m_N$. The $|\Delta S|=4$ sector is therefore invisible to nuclear decays at first order in the $|\Delta B|=2$ interaction. It enters them only through virtual weak transitions, with a suppression $\varepsilon_\sscript{W}$ in the three-kaon channels and $\varepsilon_\sscript{W}^2$ in the two-kaon channels~\cite{Aitken:2017wie}.

Neutral-baryon oscillations probe a complementary subset of sectors. The oscillation of a neutral baryon $B$ with $s_B$ strange quarks into its antiparticle changes strangeness by $2\,s_B$ units and therefore probes the sector $|\Delta S|=2\,s_B$. The oscillations of the neutron, the $\Lambda$ and the $\Xi^0$ correspond to the sectors $|\Delta S|=0$, $2$ and $4$, respectively.\footnote{The $\Sigma^0$ also belongs to the sector $|\Delta S|=2$, but its electromagnetic decay, with $\tau_{\Sigma^0}\simeq7.4\times10^{\eminus20}\,$s, precludes any observable oscillation.} Oscillations thus cover only the even sectors, while the odd sectors, $|\Delta S|=1$ and $3$, are accessible only through transitions between different baryons.

This analysis shows that existing probes cover the strangeness sectors very unevenly. The non-strange sector is constrained by both neutron--antineutron oscillations and dinucleon decays. In the $|\Delta S|=1,3$ sectors, there are no same-species baryon--antibaryon oscillations, and dedicated searches for dinucleon decays into $\pi K$ or $KKK$ final states have yet to be performed.\footnote{For a compilation of experimentally searched nucleon and dinucleon decay channels, see Ref.~\cite{Heeck:2019kgr}.} The only direct constraint in these sectors is the CLAS search for $\Lambda\to\bar p\pi^+$~\cite{McCracken:2015coa}, which covers a single decay mode in the $|\Delta S|=1$ sector, while the $|\Delta S|=3$ sector remains without any direct probe. The $|\Delta S|=2$ sector is probed by $\Lambda-\bar\Lambda$ oscillations and $NN\to KK$, but these observables do not directly constrain coefficients such as $C_{n\Xi^0}$ and $C_{\Sigma^+\Sigma^{\eminus}}$. Finally, the $|\Delta S|=4$ sector is kinematically inaccessible in dinucleon decay, and no search for $\Xi^0-\bar\Xi^0$ oscillations has been reported. Thus, substantial parts of the strange sectors remain without direct probes, motivating searches in channels that have received little or no experimental attention.

\section{Hyperon Decays}
\label{sec:hyperon_decays}
Closing the gaps in the coverage of the strangeness sectors identified in Sec.~\ref{sec:existing_probes} requires observables that probe the strange sectors directly. Decays of hyperons into an antibaryon and a meson provide such observables. Octet hyperons populate the sectors $|\Delta S|=1$, $2$ and $3$, and the $\Omega^{\eminus}$, a member of the $\SU(3)$ decuplet, extends the reach to $|\Delta S|=4$, so that hyperon decays constitute the only class of $|\Delta B|=2$ observables that directly probes \emph{every} strange sector. In addition, they involve free baryons and therefore require no nuclear-structure input~\cite{BasiBeneito:2026feb,Beneito:2026ssg,iBeneito:2025mfq,Goity:1994dq,Aitken:2017wie}, include charged parents that cannot oscillate, and probe the one-meson couplings $C^h_{ij}$, which do not enter oscillations at tree level. In this section we classify these decays according to the strangeness sectors, derive their amplitudes at tree level in B$\chi$PT, and obtain the corresponding decay widths. Their sensitivity relative to nuclear probes is assessed sector by sector in Sec.~\ref{sec:pheno}.

\subsection{Decay Channels and Sector Assignment}
\label{sec:channels}
We consider two-body decays of the form
\begin{equation}\label{eq:process}
B_i(p_i)\to\bar B_f(p_f)+P(q)\,,\qquad q=p_i-p_f\,,
\end{equation}
where $B_i$ and $B_f$ belong to the baryon octet, $P$ is a pseudoscalar meson, and $B_f$ labels the baryon whose antiparticle appears in the final state. These transitions have $\Delta B=-2$ and $\Delta L=0$, and they are induced at tree level by the zero- and one-meson couplings of Eq.~\eqref{eq:LBchPT}. The outgoing meson $P$ is created by the field $\pi_h$ with $h=\bar P$, so the local coupling relevant for a given decay is $C^{\bar P}_{if}$, e.g., $C^{\pi^{\eminus}}_{\Lambda p}$ for $\Lambda\to\bar p\pi^{+}$.

If $s_i$ and $s_f$ denote the numbers of strange quarks in $B_i$ and $B_f$, and $S_P$ the strangeness of the outgoing meson, each direct decay belongs to the sector
\begin{equation}\label{eq:decay_sector}
|\Delta S|=s_i+s_f+S_P\,,
\end{equation}
in accordance with Eq.~\eqref{eq:sector_rule}.

Electric-charge conservation and the two-body threshold require
\begin{equation}\label{eq:channel_conditions}
Q_i=-Q_f+Q_P\,,\qquad m_i>m_f+m_P\,,
\end{equation}
where $Q_f$ denotes the charge of $B_f$, so that the outgoing antibaryon carries charge $-Q_f$. For octet parents, thirteen channels satisfy both conditions. All of them contain a pion, since no final state with a kaon or an $\eta$ is kinematically open. The upper part of Table~\ref{tab:modes} lists these channels grouped by sector, together with their energy release $\Delta m\equiv m_i-m_f-m_P$ and the final-state momentum $|\mathbf q|$. The octet channels populate the sectors $|\Delta S|=1$, with $\Lambda$ and $\Sigma$ parents, $|\Delta S|=2$, with $\Xi\to\bar N\pi$, and $|\Delta S|=3$, with $\Xi\to\bar\Lambda\pi$.\footnote{As for its oscillation, the electromagnetic decay of the $\Sigma^0$ suppresses its $|\Delta B|=2$ branching fractions, here by $\tau_{\Sigma^0}/\tau_\Lambda\simeq2.8\times10^{\eminus10}$ relative to those of the $\Lambda$. We list the two $\Sigma^0$ modes for completeness only.}

\begin{table}[t]
\centering
\renewcommand{\arraystretch}{1.4}
\setlength{\tabcolsep}{7pt}
\begin{tabular}{ccccc}
\toprule
$\boldsymbol{|\Delta S|}$ & \textbf{Decay} & \stack{\textbf{Local}\\\textbf{coupling}} & \stack{$\boldsymbol{\Delta m}$\\\textbf{[MeV]}} & \stack{$\boldsymbol{|\mathbf q|}$\\\textbf{[MeV]}}\\
\midrule
\multirow{7}{*}{1}
& $\Lambda\to\bar p\pi^+$ & $C^{\pi^-}_{\Lambda p}$ & 37.8 & 100.6\\
& $\Lambda\to\bar n\pi^0$ & $C^{\pi^0}_{\Lambda n}$ & 41.1 & 104.0\\
& $\Sigma^+\to\bar n\pi^+$ & $C^{\pi^-}_{\Sigma^+n}$ & 110.2 & 185.0\\
& $\Sigma^-\to\bar n\pi^-$ & $C^{\pi^+}_{\Sigma^-n}$ & 118.3 & 193.1\\
& $\Sigma^-\to\bar p\pi^0$ & $C^{\pi^0}_{\Sigma^-p}$ & 124.2 & 196.9\\
& $\Sigma^0\to\bar p\pi^+$\,$^\dagger$ & $C^{\pi^-}_{\Sigma^0p}$ & 114.8 & 189.6\\
& $\Sigma^0\to\bar n\pi^0$\,$^\dagger$ & $C^{\pi^0}_{\Sigma^0n}$ & 118.1 & 191.0\\
\noalign{\vskip 2pt}
\cdashline{1-5}[.4pt/2pt]
\noalign{\vskip 4pt}
\multirow{4}{*}{2}
& $\Xi^0\to\bar p\pi^+$ & $C^{\pi^-}_{\Xi^0p}$ & 237.0 & 299.1\\
& $\Xi^0\to\bar n\pi^0$ & $C^{\pi^0}_{\Xi^0n}$ & 240.3 & 299.7\\
& $\Xi^-\to\bar p\pi^0$ & $C^{\pi^0}_{\Xi^-p}$ & 248.5 & 306.3\\
& $\Xi^-\to\bar n\pi^-$ & $C^{\pi^+}_{\Xi^-n}$ & 242.6 & 303.7\\
\noalign{\vskip 2pt}
\cdashline{1-5}[.4pt/2pt]
\noalign{\vskip 4pt}
\multirow{2}{*}{3}
& $\Xi^0\to\bar\Lambda\pi^0$ & $C^{\pi^0}_{\Xi^0\Lambda}$ & 64.2 & 135.2\\
& $\Xi^-\to\bar\Lambda\pi^-$ & $C^{\pi^+}_{\Xi^-\Lambda}$ & 66.5 & 139.5\\
\midrule
\multicolumn{5}{c}{\textit{$\Omega^-$ parent}}\\
\midrule
\multirow{2}{*}{2}
& $\Omega^-\to\bar n K^-$ & -- & 239.2 & 415.4\\
& $\Omega^-\to\bar p\bar K^0$ & -- & 236.6 & 413.6\\
\noalign{\vskip 2pt}
\cdashline{1-5}[.4pt/2pt]
\noalign{\vskip 4pt}
\multirow{4}{*}{3}
& $\Omega^-\to\bar\Lambda K^-$ & -- & 63.1 & 211.2\\
& $\Omega^-\to\bar p\pi^0$ & -- & 599.2 & 562.5\\
& $\Omega^-\to\bar n\pi^-$ & -- & 593.3 & 561.0\\
& $\Omega^-\to\bar p\eta$ & -- & 186.3 & 373.0\\
\noalign{\vskip 2pt}
\cdashline{1-5}[.4pt/2pt]
\noalign{\vskip 4pt}
\multirow{4}{*}{4}
& $\Omega^-\to\bar\Lambda\pi^-$ & -- & 417.2 & 448.7\\
& $\Omega^-\to\bar\Sigma^0\pi^-$ & -- & 340.2 & 392.7\\
& $\Omega^-\to \bar\Sigma^+\pi^0$ & -- & 348.1 & 396.4\\
& $\Omega^-\to\bar pK^0$ & -- & 236.6 & 413.6\\
\bottomrule
\end{tabular}
\caption{Kinematically open two-body decays of hyperons into an antibaryon and a pseudoscalar meson, grouped by parent and by strangeness sector. For each channel we give the local coupling of Eq.~\eqref{eq:LBchPT} that induces it, the energy release $\Delta m=m_i-m_f-m_P$ and the final-state momentum $|\mathbf q|$ in the parent rest frame. Octet parents decay only into an antibaryon and a pion, whereas the $\Omega^{\eminus}$ also accesses final states with a kaon or an $\eta$. Channels marked with $^\dagger$ are strongly suppressed by the electromagnetic decay of the $\Sigma^0$ and are listed for completeness only. The $\Omega^{\eminus}$ channels require $|\Delta B|=2$ couplings of the decuplet, which are not contained in Eq.~\eqref{eq:LBchPT}, as indicated by the dashes. A kinematically allowed channel may nevertheless vanish for a particular choice of Wilson coefficients.}
\label{tab:modes}
\end{table}

The $|\Delta S|=4$ sector requires a parent with three strange quarks. The only such hyperon is the $\Omega^{\eminus}$, which decays weakly with $\tau_{\Omega} \simeq0.82 \times10^{\eminus10}\,\mathrm{s}$. Ten two-body decays of the $\Omega^{\eminus}$ into an octet antibaryon and a pseudoscalar meson are kinematically open. They are listed in the lower part of Table~\ref{tab:modes} and populate the sectors $|\Delta S|=2$, $3$ and $4$, with the $|\Delta S|=4$ sector reached through $\Omega^{\eminus}\to\bar\Lambda\pi^{\eminus}$, $\bar\Sigma^0\pi^{\eminus}$, $\bar{\Sigma}^+\pi^0$ and $\bar pK^0$. Since the $\Omega^{\eminus}$ is a spin-$\tfrac32$ member of the baryon decuplet, its decays are induced by $|\Delta B|=2$ couplings of decuplet fields, which are not contained in Eq.~\eqref{eq:LBchPT}. Their hadronic description is therefore beyond the scope of the present analysis, and we consider the $\Omega^{\eminus}$ channels only at the level of kinematics and sector assignment.

For neutral parents, a given final state can also be reached through oscillation into the antibaryon, followed by an ordinary weak decay. Among the channels of Table~\ref{tab:modes}, this applies to $\Lambda\to\bar p\pi^+$ and $\Lambda\to\bar n\pi^0$, which receive an oscillation-induced contribution from the $|\Delta S|=2$ coefficient $C_{\Lambda\Lambda}$ through $\bar\Lambda\to\bar p\pi^+$ and $\bar\Lambda\to\bar n\pi^0$, and to $\Xi^0\to\bar\Lambda\pi^0$, which receives one from the $|\Delta S|=4$ coefficient $C_{\Xi^0\Xi^0}$ through $\bar\Xi^0\to\bar\Lambda\pi^0$. The latter provides access to the $|\Delta S|=4$ sector with an octet parent and without decuplet couplings. In each case, the direct and oscillation-induced contributions belong to adjacent sectors. The decays $\Xi^0\to\bar p\pi^+$ and $\Xi^0\to\bar n\pi^0$ receive no such contribution, since $\bar\Xi^0\to\bar N\pi$ would require a strangeness change of two units in a single weak decay~\cite{He:2023cqg}. The interplay between direct decay and oscillation is discussed in Sec.~\ref{sec:pheno}.

\subsection{Tree-Level Amplitudes}
\label{sec:amplitudes}
\begin{figure*}[t]
\centering
\includegraphics[width=0.95\textwidth]{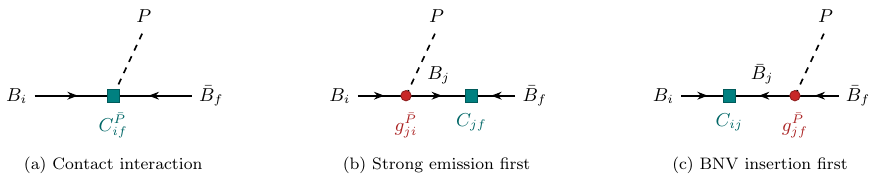}
\caption{Tree-level contributions to $B_i\to\bar B_fP$: (a) the local one-meson coupling, (b) strong meson emission followed by a $|\Delta B|=2$ insertion, and (c) a $|\Delta B|=2$ insertion followed by strong meson emission. Squares denote $|\Delta B|=2$ vertices, with the couplings of Eq.~\eqref{eq:LBchPT}, and dots denote strong axial vertices, with the couplings of Eq.~\eqref{eq:Lstrong}. Arrows indicate fermion flow. The intermediate baryon $B_j$ is virtual and runs over all octet states allowed by the vertices.}
\label{fig:topologies}
\end{figure*}
At tree level, a decay of the form of Eq.~\eqref{eq:process} receives two kinds of contributions: a local contribution from the one-meson coupling $C^{\bar P}_{if}$, and baryon-pole contributions, in which a zero-meson coupling of Eq.~\eqref{eq:LBchPT} is combined with an ordinary strong meson--baryon vertex. The strong vertices follow from the leading-order B$\chi$PT Lagrangian~\cite{BasiBeneito:2026feb}, whose terms with one meson can be written as
\begin{equation}\label{eq:Lstrong}
\mathcal{L}_{\rm B\chi PT}^{\sscript{LO}}\supset\frac{1}{f_\pi}\sum_{i,j}\sum_h g^h_{ji}\,\big(\bar B_j\gamma^\mu\gamma_5B_i\big)\,\partial_\mu \pi_h\,,
\end{equation}
where the fields are labeled as in Eq.~\eqref{eq:LBchPT}. The couplings $g^h_{ji}$ are linear combinations of the axial couplings $D\simeq0.80$ and $F\simeq0.46$~\cite{Bali:2022qja,Jenkins:1990jv,Gasser:1987rb}, with coefficients fixed by $\SU(3)$ flavor symmetry. For instance, $g^{\pi^\eminus}_{np}=D+F$ governs the transition $p\to n\pi^+$, and $D+F\simeq1.26$ is consistent with the nucleon axial coupling $g_A\simeq1.27$~\cite{ParticleDataGroup:2026mpi}.

Combining the vertices of Eqs.~\eqref{eq:LBchPT} and~\eqref{eq:Lstrong}, the decay proceeds through the three topologies shown in Fig.~\ref{fig:topologies}. In the contact diagram~(a), the coupling $C^{\bar P}_{if}$ produces the final state directly. In the pole diagrams, a zero-meson coupling is combined with strong meson emission, which occurs either before the $|\Delta B|=2$ insertion, $B_i\to B_jP$ followed by $B_j\to\bar B_f$~(b), or after it, $B_i\to\bar B_j$ followed by $\bar B_j\to\bar B_fP$~(c). The intermediate baryon $B_j$ is virtual, so the strong transitions need not be kinematically allowed, and the pole contributions are summed over all octet states compatible with the vertices.\footnote{In diagram~(c), the strong vertex acts on an antibaryon and carries the coupling $g^{\bar P}_{jf}$ of the transition $B_f\to B_jP$, since $\bar B_j\gamma^\mu\gamma_5B_f=\bar B^c_f\gamma^\mu\gamma_5B^c_j$.}

The on-shell amplitude can be parametrized as
\begin{equation}\label{eq:Mpar}
\mathcal{M}(B_i\to\bar B_fP)=\frac{1}{f_\pi}\,\bar u_f\big(a_{if}+b_{if}\gamma_5\big)u_i\,,
\end{equation}
where the outgoing antibaryon is described as the particle of the charge-conjugate field $B_f^c$, so that $\sum_s u_f\bar u_f=\slashed{p}_f+m_f$. The reduced amplitudes $a_{if}$ and $b_{if}$ have mass dimension one and multiply the scalar and pseudoscalar structures, which correspond to the $S$- and $P$-wave components of the decay, respectively. Reducing the Dirac structures of the three diagrams with the on-shell conditions $\slashed{p}_iu_i=m_iu_i$ and $\bar u_f\slashed{p}_f=m_f\bar u_f$, one finds, up to an overall phase,
\skalek{1}{2}{eq:ab_master}{
a_{if}&=C^{\bar P}_{if}\,,
\\
b_{if}&=(m_i+m_f)\Bigg[\sum_j\frac{g^{\bar P}_{jf}\,C_{ij}}{m_i-m_j}-\sum_j\frac{g^{\bar P}_{ji}\,C_{jf}}{m_j-m_f}\Bigg]\,,
}
where the first sum corresponds to diagram~(c) and the second to diagram~(b) of Fig.~\ref{fig:topologies}. No identical-field factors arise for the channels of Table~\ref{tab:modes}.

Equation~\eqref{eq:ab_master} separates the two partial waves: for the scalar bilinears of Eq.~\eqref{eq:LBchPT}, the local coupling contributes only to the $S$-wave and the zero-meson couplings only to the $P$-wave, in every channel.\footnote{A pseudoscalar bilinear $\bar B_i^c\gamma_5B_j$ would exchange the roles of $a_{if}$ and $b_{if}$, with suppressed pole factors $(m_i-m_f)/(m_i+m_j)$ and $(m_i-m_f)/(m_j+m_f)$. Such structures do not appear in the leading-order realizations of Ref.~\cite{BasiBeneito:2026feb}.} The pole factors $(m_i+m_f)/(m_i-m_j)$ and $(m_i+m_f)/(m_j-m_f)$ are enhanced by the small mass splittings within the octet. This enhancement compensates the kinematic suppression of the $P$-wave near threshold, so that both waves can be of comparable size. Contributions to the same wave from different diagrams and intermediate states add coherently. Decuplet intermediate states are absent at this order, since Eq.~\eqref{eq:LBchPT} contains only octet fields.

\subsection{Decay Widths}
\label{sec:widths}
Averaging over the spin of the initial baryon and summing over that of the antibaryon, Eq.~\eqref{eq:Mpar} gives
\skalek{1}{2}{eq:M2}{
\langle |\mathcal M|^2 \rangle = \frac{1}{f_\pi^2}\Big[Q_+|a_{if}|^2+Q_-|b_{if}|^2\Big]\,,
}
where $Q_\pm=(m_i\pm m_f)^2-m_P^2$. The $S$- and $P$-wave amplitudes do not interfere in the unpolarized rate, and their interference enters only polarization observables. The partial width reads
\skalek{0.96}{2}{eq:width_hyp}{
\Gamma(B_i\to\bar B_fP)=K_+|a_{if}|^2+K_-|b_{if}|^2\,,
\quad
K_\pm=\frac{|\mathbf q|\,Q_\pm}{8\,\pi \,m_i^2\,f_\pi^2}\,,
}
with $|\mathbf q|=\lambda^{1/2}(m_i^2,m_f^2,m_P^2)/(2m_i)$ the final-state momentum listed in Table~\ref{tab:modes} and $\lambda$ the K\"all\'en function. The ratio $K_-/K_+=Q_-/Q_+$ quantifies the kinematic suppression of the $P$-wave, which ranges from $Q_-/Q_+\simeq3\times10^{\eminus3}$ for $\Lambda\to\bar p\pi^+$ to $Q_-/Q_+\simeq2.4\times10^{\eminus2}$ for $\Xi\to\bar N\pi$.

Since $a_{if}$ and $b_{if}$ are linear combinations of the Wilson coefficients, $a_{if}=\sum_k\hat a^{\,k}_{if}\,\cC_k$ and $b_{if}=\sum_k\hat b^{\,k}_{if}\,\cC_k$, each partial width is a positive-semidefinite quadratic form,
\skalek{1}{2}{eq:quadratic_form}{
\Gamma(B_i\to\bar B_fP)=\sum_{k,\ell}\cC_k^*\,H^{k\ell}_{if}\,\cC_\ell\,,
}
where $H^{k\ell}_{if}=K_+\,\hat a^{\,k*}_{if}\hat a^{\,\ell}_{if}+K_-\,\hat b^{\,k*}_{if}\hat b^{\,\ell}_{if}$. This representation retains the interference between different operators, including possible cancellations, so that the experimental bound on the branching fraction, $\mathrm{BR}=\tau_i\,\Gamma$, constrains a combination of Wilson coefficients rather than each of them separately.

\section{Phenomenology}
\label{sec:pheno}
We now assess what hyperon decays can probe in each strangeness sector and how their sensitivity compares with that of nuclear probes. Two features determine this comparison. First, for neutral parents, the final states of Table~\ref{tab:modes} also arise through baryon--antibaryon oscillation, which dominates over the direct decay for comparable couplings. Second, nuclear probes reach the sectors with $|\Delta S|\le3$ at tree level, but the $|\Delta S|=4$ sector only through weak transitions. We first discuss the interplay between direct decay and oscillation and then turn to the individual sectors, whose global coverage is summarized in Sec.~\ref{sec:coverage}.

\subsection{Direct Decay and Oscillation}
\label{sec:osc}
For a neutral parent $B_i$, the final state $\bar B_fP$ can be reached either directly, through the amplitude $\mathcal A_{\sscript{dir}}$ of Eq.~\eqref{eq:Mpar}, or through oscillation into $\bar B_i$, followed by the ordinary weak decay $\bar B_i\to\bar B_fP$ with amplitude $\bar{\mathcal A}_{\sscript{SM}}$. The oscillation is governed by the mass-mixing parameter $\delta m_i=2|C_{ii}|$~\cite{BasiBeneito:2026feb}. For $\delta m_i\ll\Gamma_i$ and negligible environmental effects, the amplitude for a state produced as $B_i$ at $t=0$ reads
\begin{equation}\label{eq:At}
    \mathcal A\big(B_i(t)\to\bar B_fP\big)=e^{-(im_i+\Gamma_i/2)t}\Big[\mathcal A_{\sscript{dir}}-i\,\delta m_i\,t\,\bar{\mathcal A}_{\sscript{SM}}\Big]\,,
\end{equation}
and the time-integrated branching fraction is
\begin{equation}\label{eq:BRtot}
\mathrm{BR}=\mathrm{BR}_{\sscript{dir}}+2\bigg(\frac{\delta m_i}{\Gamma_i}\bigg)^2\mathrm{BR}(\bar B_i\to\bar B_fP)+\mathrm{BR}_{\sscript{int}}\,,
\end{equation}
where the second term, $\mathrm{BR}_{\sscript{osc}}$, is the oscillation-induced contribution. The interference term satisfies $|\mathrm{BR}_{\sscript{int}}|\le\sqrt2\,(\mathrm{BR}_{\sscript{dir}}\,\mathrm{BR}_{\sscript{osc}})^{1/2}$. It connects only partial waves of equal parity and depends on the relative phase of the $|\Delta B|=2$ and weak amplitudes. In the language of Fig.~\ref{fig:topologies}, the oscillation corresponds to diagram~(c) with $j=i$, a weak instead of a strong vertex, and an on-shell intermediate antibaryon, whose propagator is resummed into the time evolution of Eq.~\eqref{eq:At}.

The two contributions in Eq.~\eqref{eq:BRtot} scale very differently with the hyperon width. The direct term is suppressed by a single power of $\Gamma_i$, $\mathrm{BR}_{ \sscript{dir}} = K_+|C^{\bar P}_{if}|^2 /\Gamma_i$ for a contact coupling with $K_+\sim1\,\gev^{\eminus1}$ from Eq.~\eqref{eq:width_hyp}, whereas the oscillation-induced term is enhanced by two powers, $\mathrm{BR}_{ \sscript{osc}}=8|C_{ii}|^2\,\mathrm{BR}(\bar B_i\to\bar B_fP)/\Gamma_i^2$. For couplings of comparable size, $|C_{ii}|\simeq|C^{\bar P}_{if}|$, their ratio is
\begin{equation}\label{eq:dominance}
\frac{\mathrm{BR}_{\sscript{osc}}}{\mathrm{BR}_{\sscript{dir}}}\simeq\frac{8\,\mathrm{BR}(\bar B_i\to\bar B_fP)}{K_+\Gamma_i}\sim10^{15}\,,
\end{equation}
since hyperon widths are of order $\Gamma_i \sim1 0^{ \eminus15} \,\gev$. Since the LECs in Eq.~\eqref{eq:matching} are of similar size~\cite{Rinaldi:2018osy,Rinaldi:2019thf}, all hadronic couplings are comparable for generic Wilson coefficients. A search for $\bar B_fP$ in the decay of a neutral hyperon is therefore primarily sensitive to oscillation, and a signal would be dominated by the direct decay only if $C_{ii}$ were suppressed relative to the direct couplings by more than about seven orders of magnitude. The interference cannot, however, cancel the rate: the bound on $\mathrm{BR}_{\sscript{int}}$ implies $\mathrm{BR}_{\sscript{dir}},\,\mathrm{BR}_{\sscript{osc}}\le2\,\mathrm{BR}$ for any relative phase, so that a single limit constrains both mechanisms, at the cost of at most a factor $\sqrt2$ in each coupling.

\subsection{\texorpdfstring{$\boldsymbol{|\Delta S|=1}$}{|Delta S|=1} and \texorpdfstring{$\boldsymbol{|\Delta S|=2}$}{|Delta S|=2} Sectors}
\label{sec:sectors12}
The sectors $|\Delta S|=1$ and $2$ are the only ones probed by an existing hyperon search. We interpret this search in terms of both sectors, compare the resulting bounds with those of nuclear probes, and discuss the remaining hyperon channels.

\subsubsection{$\Lambda\to\bar p\pi^+$ Decay}
The only existing search for a $|\Delta B|=2$ hyperon decay is the CLAS limit~\cite{McCracken:2015coa}
\begin{equation}\label{eq:CLAS}
\mathrm{BR}(\Lambda\to\bar p\pi^+)<9\times10^{\eminus7}\quad(90\%\ \mathrm{C.L.})\,.
\end{equation}
According to Eq.~\eqref{eq:BRtot}, this limit constrains the sum of a direct contribution, which depends on the $|\Delta S|=1$ couplings, and an oscillation-induced contribution, which depends on the $|\Delta S|=2$ coupling $C_{\Lambda\Lambda}$ through $\delta m_\Lambda=2|C_{\Lambda\Lambda}|$. We first compute the direct contribution and then interpret the limit in terms of both sectors.

The direct amplitude receives three contributions. In addition to the contact coupling $C^{\pi^\eminus}_{\Lambda p}$, each pole topology admits a single intermediate state, fixed by charge conservation and by the conservation of strangeness at the strong vertex. If the pion is emitted first, the decay proceeds through $\Lambda\to\Sigma^{\eminus}\pi^+$, followed by the conversion $\Sigma^{\eminus}\to\bar p$ through $C_{p\Sigma^{\eminus}}$. If the $|\Delta B|=2$ insertion comes first, $\Lambda\to\bar n$ through $C_{n\Lambda}$ is followed by $\bar n\to\bar p\pi^+$. 

With the strong couplings $g^{\pi^\eminus}_{\Sigma^{\eminus}\Lambda}=2D/\sqrt6$ and $g^{\pi^\eminus}_{np}=D+F$, Eq.~\eqref{eq:ab_master} gives
\skalek{1}{2}{eq:ab_Lambda}{
a_{\Lambda p}=C^{\pi^\eminus}_{\Lambda p}\,,
\qquad
b_{\Lambda p}=14.69\,\big(C_{n\Lambda}-0.352\,C_{p\Sigma^{\eminus}}\big)\,,
}
with the pole factors $(m_\Lambda+m_p)/(m_\Lambda-m_n)\simeq11.7$ and $(m_\Lambda+m_p)/(m_{\Sigma^{\eminus}}-m_p)\simeq7.9$ reflecting the small mass splittings within the octet. Inserting Eq.~\eqref{eq:ab_Lambda} into Eq.~\eqref{eq:width_hyp} yields the direct width
\skalek{1}{2}{eq:Gamma_Lambda}{
\Gamma_{\sscript{dir}}(\Lambda\to\bar p\pi^+)&\simeq
\big(0.794\,\gev^{\eminus1}\big)\big|C^{\pi^\eminus}_{\Lambda p}\big|^2
\\&+\big(0.490\,\gev^{\eminus1}\big)\big|C_{n\Lambda}-0.352\,C_{p\Sigma^{\eminus}}\big|^2\,.
}
The kinematic suppression of the $P$-wave, $Q_-/Q_+\simeq2.9\times10^{\eminus3}$, is compensated by the pole enhancement, $14.69^2\simeq216$, so that the direct decay is about equally sensitive to the contact coupling and to the zero-meson couplings. The two pole contributions cancel for $C_{p\Sigma^{\eminus}}/C_{n\Lambda}\simeq2.84$, in which case only the contact coupling is constrained.

For comparable couplings, the oscillation-induced contribution exceeds the direct one by $\mathrm{BR}_{\sscript{osc}}/\mathrm{BR}_{\sscript{dir}}\simeq2.6\times10^{15}$, as discussed in Sec.~\ref{sec:osc}. With $\mathrm{BR}(\bar\Lambda\to\bar p\pi^+)\simeq0.64$~\cite{ParticleDataGroup:2026mpi}, and assuming that the CLAS acceptance applies to the $t^2e^{\eminus\Gamma_\Lambda t}$ distribution of oscillation-induced decays, the limit of Eq.~\eqref{eq:CLAS} implies
\begin{equation}\label{eq:CLL_CLAS}
|C_{\Lambda\Lambda}|<1.0\times10^{\eminus18}\,\gev\,,
\end{equation}
comparable to the bound $|C_{\Lambda\Lambda}|<1.1\times10^{\eminus18}\,\gev$ from the dedicated BESIII search for $\Lambda-\bar\Lambda$ oscillations~\cite{BESIII:2024gcd,BasiBeneito:2026feb}. The CLAS search therefore constrains the $|\Delta S|=2$ sector at a level competitive with direct oscillation searches.

If instead the direct contribution dominates, the CLAS limit corresponds to $\Gamma_{\sscript{dir}}(\Lambda\to\bar p\pi^+)<2.25\times10^{\eminus21}\,\gev$, and Eq.~\eqref{eq:Gamma_Lambda} gives, taking one term at a time,
\begin{equation}\label{eq:direct_CLAS}
\begin{aligned}
\big|C^{\pi^\eminus}_{\Lambda p}\big|&<5.3\times10^{\eminus11}\,\gev\,,\\
\big|C_{n\Lambda}-0.352\,C_{p\Sigma^{\eminus}}\big|&<6.8\times10^{\eminus11}\,\gev\,.
\end{aligned}
\end{equation}
For a single zero-meson coupling, this corresponds to $|C_{n\Lambda}|<6.8\times10^{\eminus11}\,\gev$ or $|C_{p\Sigma^{\eminus}}|<1.9\times10^{\eminus10}\,\gev$. These bounds are weaker than that on $C_{\Lambda\Lambda}$ by about eight orders of magnitude, reflecting the dominance of oscillation discussed in Sec.~\ref{sec:osc}.

Equations~\eqref{eq:CLL_CLAS} and~\eqref{eq:direct_CLAS} assume that a single mechanism dominates. Since the interference cannot cancel the rate, the CLAS limit bounds both contributions simultaneously for any relative phase. Allowing for maximal destructive interference, and assuming equal acceptance for the two decay-time distributions, it implies $|C_{\Lambda\Lambda}|<1.5\times10^{\eminus18}\,\gev$, $|C^{\pi^\eminus}_{\Lambda p}|<7.5\times10^{\eminus11}\,\gev$ and $|C_{n\Lambda}-0.352\,C_{p\Sigma^{\eminus}}|<9.6\times10^{\eminus11}\,\gev$. These bounds do not resolve cancellations within the pole combination.

\subsubsection{Comparison with Dinucleon Decays}
The bounds of Eqs.~\eqref{eq:CLL_CLAS} and~\eqref{eq:direct_CLAS} should be compared with those of nuclear probes, which reach the two sectors in different ways. In the $|\Delta S|=2$ sector, dinucleon decay into two kaons is kinematically open, and $C_{\Lambda\Lambda}$ contributes to $pp\to K^+K^+$ at tree level through baryon exchange. The Super-Kamiokande limit on this channel~\cite{Super-Kamiokande:2014hie} implies $|C_{\Lambda\Lambda}|<9.0\times10^{\eminus33}\,\gev$~\cite{iBeneito:2025mfq,Aitken:2017wie,BasiBeneito:2026feb}, about fourteen orders of magnitude below Eq.~\eqref{eq:CLL_CLAS}.

In the $|\Delta S|=1$ sector, no dinucleon decay into $\pi K$ has been searched for, but existing data still constrain the direct couplings through a single virtual weak transition, as anticipated in Sec.~\ref{sec:independence}. At leading order in the weak chiral Lagrangian, $\Delta S=1$ transitions among octet baryons are governed by two constants, $h_D$ and $h_F$~\cite{iBeneito:2025mfq,Jenkins:1991bt,Borasoy:1998ku}. Expanding to first order in the mesons yields the local vertex $w_s\,\bar\Lambda p\,\pi^\eminus$, with $w_s=-i(h_D+3h_F)^*/(\sqrt6f_\pi)$ and $|w_s| \simeq 3.5\times10^{\eminus7}$ for the values of Ref.~\cite{iBeneito:2025mfq}, in line with the estimate $\varepsilon_{ \sscript{W}} \sim 10^{\eminus7}$ of Sec.~\ref{sec:independence}. 

Through this vertex, the contact coupling $C^{\pi^\eminus}_{\Lambda p}$ contributes to $pp\to\pi^+\pi^+$ via $\Lambda$ exchange: one proton turns into a $\Lambda$ by emitting a $\pi^+$, and the $|\Delta B|=2$ vertex annihilates the $\Lambda$ and the second proton into the other $\pi^+$. Since the contact coupling combined with the parity-violating weak vertex acts as a scalar two-proton structure, the annihilation proceeds from a $P$-wave $pp$ state, with $\sigma v_{\sscript{rel}}\propto|\mathbf p|^2$ near threshold. Evaluating the exchange amplitude in the short-range approximation of Ref.~\cite{BasiBeneito:2026feb}, with $\kappa_A^N\simeq9$, $\rho_N\simeq2\times10^{\eminus3}\,\gev^3$ and $k_F=200\,\mev$, gives the nuclear width
\begin{equation}\label{eq:pp_pipi_rate}
\Gamma_A(pp\to\pi^+\pi^+)\simeq\big(6.3\times10^{\eminus16}\,\gev^{\eminus1}\big)\big|C^{\pi^\eminus}_{\Lambda p}\big|^2\,,
\end{equation}
to be compared with the coefficient $0.794\,\gev^{\eminus1}$ of the direct hyperon decay in Eq.~\eqref{eq:Gamma_Lambda}. The Super-Kamiokande limit $\tau_A>7.22\times10^{31}\,$yr~\cite{Super-Kamiokande:2015jbb}, corresponding to $\Gamma_A<2.9\times10^{\eminus64}\,\gev$, then implies
\begin{equation}\label{eq:pp_pipi_bound}
\big|C^{\pi^\eminus}_{\Lambda p}\big|\lesssim6.8\times10^{\eminus25}\,\gev\,,
\end{equation}
fourteen orders of magnitude below the direct bound of Eq.~\eqref{eq:direct_CLAS}. Equivalently, the contact contribution to $\mathrm{BR}(\Lambda\to\bar p\pi^+)$ is restricted to below $2\times10^{\eminus34}$, about twenty-eight orders of magnitude below the CLAS limit. This assumes no cancellation with $|\Delta S|=0$ contributions to the same process. A dedicated search for $NN\to\pi K$, to which the $|\Delta S|=1$ couplings contribute at tree level, would strengthen this constraint by several further orders of magnitude.

\begin{figure}[t]
    \centering
    \includegraphics[width=0.9\linewidth]{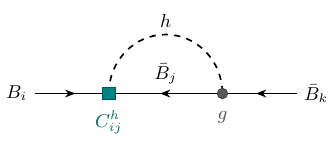}
    \caption{One-loop contribution of a one-meson coupling $C^h_{ij}$ to a two-baryon $|\Delta B|=2$ structure, obtained by reabsorbing the meson of Fig.~\ref{fig:topologies}(a) on the baryon line. The square denotes the $|\Delta B|=2$ vertex and the dot the absorbing vertex $g$. If $g$ is the strong axial vertex of Eq.~\eqref{eq:Lstrong}, the loop generates only the pseudoscalar structure $\bar B^c_i\gamma_5B_k$; if $g$ is the parity-violating weak vertex $w_s$, it generates the scalar structure $\bar B^c_iB_k$. For $k=i$, only the latter induces $B_i-\bar B_i$ oscillation.}
    \label{fig:loop}
\end{figure}

The couplings of Table~\ref{tab:modes} can also generate two-baryon structures relevant to neutron--antineutron oscillation at one loop, if the emitted meson is reabsorbed on a baryon line, as shown in Fig.~\ref{fig:loop}. Whether these structures induce oscillation is determined by the parity of the absorbing vertex $g$. If $g$ is the strong axial vertex of Eq.~\eqref{eq:Lstrong}, the loop generates only the pseudoscalar structure $\bar B^c\gamma_5B$, whose $B\to\bar B$ matrix element is proportional to $\bar u(p)\gamma_5u(p)=0$, so that it never contributes to $\delta m_B$~\cite{Gardner:2014cma,Fujikawa:2016sft,Gardner:2017szu,Berezhiani:2018xsx}.\footnote{For
some couplings, isospin conservation provides an additional selection rule. In particular, the $\Sigma\Sigma\pi$, $\Lambda\Lambda\pi$ and $\Lambda\Sigma\eta$ structures contain no isospin-singlet component and thus cannot induce $\Lambda-\bar\Lambda$ oscillations through strong interactions in the isospin limit.} If $g$ is instead the parity-violating weak vertex $w_s$, which contains no $\gamma_5$, the loop generates the scalar structure $\bar B^cB$, which does induce oscillation, with a coefficient suppressed by about $w_s/(16\pi^2)$ relative to $C^h_{ij}$. Although it does not induce oscillation, the pseudoscalar structure contributes to dinucleon decay. There, both baryons are incoming, and $\bar B^c\gamma_5B$ annihilates them from a spin-singlet $S$ wave, whereas the scalar $\bar B^cB$ requires a $P$ wave.

Among the $|\Delta S|=1$ pion couplings, neutron--antineutron oscillation at one loop and with a single weak vertex therefore constrains only $C^{\pi^0}_{\Lambda n}$, $C^{\pi^+}_{\Sigma^{\eminus}n}$ and $C^{\pi^0}_{\Sigma^0n}$, whose meson can be absorbed through the weak $S$-wave transitions $\Lambda\to n\pi^0$, $\Sigma^{\eminus}\to n\pi^{\eminus}$ and $\Sigma^0\to n\pi^0$, turning the hyperon into a neutron. The resulting bounds are a few times $10^{\eminus25}\,\gev$, comparable to Eq.~\eqref{eq:pp_pipi_bound}. The remaining $|\Delta S|=1$ pion couplings induce oscillation only at two loops. For $C^{\pi^{\eminus}}_{\Lambda p}$ and $C^{\pi^0}_{\Sigma^{\eminus}p}$, both baryons would have to be converted into neutrons, which a single absorbed meson cannot achieve, while for $C^{\pi^{\eminus}}_{\Sigma^+n}$ the required $S$-wave amplitude of $\Sigma^+\to n\pi^+$ vanishes at leading order.

The parity suppression is most pronounced for the seven one-meson couplings of the $|\Delta S|=0$ sector, such as $C^{\pi^0}_{nn}$, which can only be closed through the strong vertex at this order and thus generate just $\bar n^c\gamma_5n$. They induce oscillation once two further weak transitions are included, one of them parity violating, at one loop and with bounds of order $10^{\eminus18}\,\gev$. Allowing up to two loops and two weak transitions, every coupling with $|\Delta S|\leq2$ contributes to neutron--antineutron oscillation in this way, as shown in Figs.~\ref{fig:coverage_dS01} and~\ref{fig:coverage_dS2}, although for most couplings the resulting bounds remain far weaker than those from dinucleon decay.

For heavy new physics, the couplings probed by $\Lambda\to\bar p\pi^+$ are therefore dominated by nuclear probes, even when the nuclear process belongs to a different sector and requires a weak transition. The same holds for all remaining couplings of both sectors, as discussed in Sec.~\ref{sec:coverage}.

\subsubsection{Further Hyperon Channels}
Although nuclear probes dominate in reach, the remaining channels of Table~\ref{tab:modes} in these sectors provide complementary information. In the $|\Delta S|=1$ sector, both pole contributions to $\Sigma^{\eminus}\to\bar p\pi^0$ involve the same zero-meson coupling, so this channel isolates $C_{p\Sigma^{\eminus}}$, while $\Lambda\to\bar n\pi^0$ and $\Sigma^+\to\bar n\pi^+$ also involve $C_{n\Sigma^0}$, which does not enter $\Lambda\to\bar p\pi^+$. Combining these channels would lift the degeneracy of Eq.~\eqref{eq:direct_CLAS}, including the cancellation at $C_{p\Sigma^{\eminus}}/C_{n\Lambda}\simeq2.84$. Since the $\Sigma^\pm$ cannot oscillate, their decays probe the $|\Delta S|=1$ couplings directly. In the $|\Delta S|=2$ sector, the decays $\Xi\to\bar N\pi$ probe $C_{n\Xi^0}$ and $C_{p\Xi^{\eminus}}$, which do not contribute to $\Lambda-\bar\Lambda$ oscillations at tree level but are constrained by $pp\to K^+K^+$, $C_{p\Xi^{\eminus}}$ at tree level and $C_{n\Xi^0}$ through a strong loop.

A signal in any of these channels, in particular in the decay of a charged hyperon, where oscillation cannot contribute, would thus be difficult to reconcile with heavy new physics. It would point either to new light states, for which the description in terms of contact interactions fails, or to cancellations between contributions of different sectors to the nuclear rates.

\subsection{\texorpdfstring{$\boldsymbol{|\Delta S|=3}$}{|Delta S|=3} and \texorpdfstring{$\boldsymbol{|\Delta S|=4}$}{|Delta S|=4} Sectors}
\label{sec:sectors34}
Unlike the sectors discussed above, the sectors $|\Delta S|=3$ and $4$ are not directly constrained by any existing search. We derive the sensitivity of the decays $\Xi\to\bar\Lambda\pi$ to both sectors, compare it with the indirect reach of nuclear probes, and close with a brief discussion of $\Omega^{\eminus}$ decays.

\subsubsection{\texorpdfstring{$\Xi\to\bar\Lambda\pi$}{Xi -> Lambdabar pi} Decays}
The decays $\Xi\to\bar\Lambda\pi$ relate the sectors $|\Delta S|=3$ and $4$ in the same way as $\Lambda\to\bar p\pi^+$ relates the sectors $|\Delta S|=1$ and $2$. The direct decays of both $\Xi^0$ and $\Xi^{\eminus}$ belong to $|\Delta S|=3$, while $\Xi^0\to\bar\Lambda\pi^0$ also receives an oscillation-induced contribution from the $|\Delta S|=4$ coupling $C_{\Xi^0\Xi^0}$, followed by the weak decay $\bar\Xi^0\to\bar\Lambda\pi^0$.

The direct amplitudes have the same structure as for $\Lambda\to\bar p\pi^+$. In $\Xi^0\to\bar\Lambda\pi^0$, if the pion is emitted first, the decay proceeds through $\Xi^0\to\Xi^0\pi^0$, followed by the conversion $\Xi^0\to\bar\Lambda$ through $C_{\Lambda\Xi^0}$. If the $|\Delta B|=2$ insertion comes first, $\Xi^0\to\bar\Sigma^0$ through $C_{\Sigma^0\Xi^0}$ is followed by $\bar\Sigma^0\to\bar\Lambda\pi^0$, while the $\bar\Lambda$ intermediate state does not contribute, since $g^{\pi^0}_{\Lambda\Lambda}=0$. In $\Xi^{\eminus}\to\bar\Lambda\pi^{\eminus}$, the corresponding intermediate states are $\Xi^0\pi^{\eminus}$, followed by the conversion through $C_{\Lambda\Xi^0}$, and $\bar\Sigma^+$, reached through $C_{\Sigma^+\Xi^{\eminus}}$. With the strong couplings $g^{\pi^0}_{\Xi^0\Xi^0}=-(D-F)/\sqrt2$, $g^{\pi^+}_{\Xi^0\Xi^{\eminus}}=D-F$ and $g^{\pi^0}_{\Sigma^0\Lambda}=g^{\pi^+}_{\Sigma^+\Lambda}=2D/\sqrt6$, Eq.~\eqref{eq:ab_master} gives
\skalek{0.955}{3}{eq:ab_Xi}{
a_{\Xi^0\Lambda}&=C^{\pi^0}_{\Xi^0\Lambda}\,,
&\qquad
b_{\Xi^0\Lambda}&=12.99\,\big(C_{\Sigma^0\Xi^0}+0.226\,C_{\Lambda\Xi^0}\big)\,,
\\[3pt]
a_{\Xi^{\eminus}\Lambda}&=C^{\pi^+}_{\Xi^{\eminus}\Lambda}\,,
&\qquad
b_{\Xi^{\eminus}\Lambda}&=12.03\,\big(C_{\Sigma^+\Xi^{\eminus}}-0.346\,C_{\Lambda\Xi^0}\big)\,.
}
The $\Sigma$ poles dominate, with pole factors $(m_\Xi+m_\Lambda)/(m_\Xi-m_\Sigma)\simeq19.9$ and $18.4$, whereas the $\Xi^0$ pole, with pole factor $12.2$, is reduced by the small combination $D-F\simeq0.34$. Inserting Eq.~\eqref{eq:ab_Xi} into Eq.~\eqref{eq:width_hyp} yields
\skalek{0.97}{2}{eq:Gamma_Xi}{
\Gamma_{\sscript{dir}}(\Xi^0\to\bar\Lambda\pi^0)&\simeq
\big(1.08\,\gev^{\eminus1}\big)\big|C^{\pi^0}_{\Xi^0\Lambda}\big|^2
\\&+\big(0.662\,\gev^{\eminus1}\big)\big|C_{\Sigma^0\Xi^0}+0.226\,C_{\Lambda\Xi^0}\big|^2\,,
\\[4pt]
\Gamma_{\sscript{dir}}(\Xi^{\eminus}\to\bar\Lambda\pi^{\eminus})&\simeq
\big(1.11\,\gev^{\eminus1}\big)\big|C^{\pi^+}_{\Xi^{\eminus}\Lambda}\big|^2
\\&+\big(0.621\,\gev^{\eminus1}\big)\big|C_{\Sigma^+\Xi^{\eminus}}-0.346\,C_{\Lambda\Xi^0}\big|^2\,.
}
As for $\Lambda\to\bar p\pi^+$, the kinematic suppression of the $P$-wave, $Q_-/Q_+\simeq4\times10^{\eminus3}$, is compensated by the pole enhancement, so that both decays are about equally sensitive to the contact and zero-meson couplings. Since three zero-meson couplings enter the two P-wave amplitudes, combining both channels constrains only two linear combinations of them, and the third is reached only through $\Omega^{\eminus} \to\bar\Lambda K^{\eminus}$ or nuclear processes. The charged channel receives no oscillation-induced contribution and therefore isolates the $|\Delta S|=3$ sector. For a benchmark sensitivity $\mathrm{BR}_{\sscript{lim}}\sim10^{\eminus7}$, taking one term at a time, the two channels reach
\skalek{0.93}{2}{eq:Xi_direct_a}{
\big|C^{\pi^0}_{\Xi^0\Lambda}\big|\lesssim1.5\times10^{\eminus11}\,\gev\,,
\qquad
\big|C^{\pi^+}_{\Xi^{\eminus}\Lambda}\big|\lesssim1.9\times10^{\eminus11}\,\gev\,,
}
for the one-meson couplings, and
\begin{equation}\label{eq:Xi_direct_b}
\begin{aligned}
\big|C_{\Sigma^0\Xi^0}+0.226\,C_{\Lambda\Xi^0}\big|&\lesssim1.9\times10^{\eminus11}\,\gev\,,
\\[3pt]
\big|C_{\Sigma^+\Xi^{\eminus}}-0.346\,C_{\Lambda\Xi^0}\big|&\lesssim2.5\times10^{\eminus11}\,\gev\,,
\end{aligned}
\end{equation}
for the zero-meson combinations, comparable to the direct bounds of Eq.~\eqref{eq:direct_CLAS} in the $|\Delta S|=1$ sector.

In $\Xi^0\to\bar\Lambda\pi^0$, the oscillation-induced contribution dominates, exceeding the direct one by $\mathrm{BR}_{\sscript{osc}}/\mathrm{BR}_{\sscript{dir}}\simeq3.3\times10^{15}$ for comparable couplings, with $\mathrm{BR}(\bar\Xi^0\to\bar\Lambda\pi^0)\simeq0.995$~\cite{ParticleDataGroup:2026mpi}. A search sensitive to branching ratios down to $\mathrm{BR}_{\sscript{lim}}$ therefore reaches
\begin{equation}\label{eq:CXX_reach}
    |C_{\Xi^0\Xi^0}|\lesssim2.5\times10^{\eminus19}\,\gev\,\bigg(\frac{\mathrm{BR}_{\sscript{lim}}}{10^{\eminus7}}\bigg)^{1/2}\,.
\end{equation}
The decay $\Xi^0\to\bar\Lambda\pi^0$ thus provides direct access to the $|\Delta S|=4$ sector, without nuclear input or decuplet couplings, while its direct component probes $|\Delta S|=3$. The two contributions can be separated through their different decay-time distributions and by comparison with $\Xi^{\eminus}\to\bar\Lambda\pi^{\eminus}$, which receives only the direct one.

\subsubsection{Comparison with Dinucleon Decays}
Dinucleon decays probe the sectors $|\Delta S|=3$ and $4$ only indirectly, through virtual weak transitions to sectors with existing searches. In the $|\Delta S|=3$ sector, dinucleon decay into three kaons is kinematically open and receives tree-level contributions from the $|\Delta S|=3$ couplings, but no such search has been performed. A single weak transition, however, connects these couplings to the $|\Delta S|=2$ sector, and thus to $pp\to K^+K^+$~\cite{Aitken:2017wie}. Rescaling the bound on $C_{\Lambda\Lambda}$ from this channel by $\varepsilon_{ \sscript{W}}\sim10^{\eminus7}$ gives an indirect reach of order $10^{\eminus25}\,\gev$. This lies about fourteen orders of magnitude below the reach of Eqs.~\eqref{eq:Xi_direct_a} and~\eqref{eq:Xi_direct_b}, so that, as in the sectors $|\Delta S|=1$ and $2$, nuclear probes dominate.

The $|\Delta S|=4$ sector differs qualitatively. Dinucleon decay into four kaons is kinematically forbidden, and $C_{\Xi^0\Xi^0}$ reaches $pp\to K^+K^+$ only through two weak transitions, for instance by converting both $\Xi^0$ into $\Lambda$ baryons. The corresponding suppression, $\varepsilon_{\sscript{W}}^2\sim10^{\eminus14}$, is confirmed by an explicit evaluation of this route, which yields~\cite{Beneito:2026ssg}
\begin{equation}\label{eq:CXX_nuclear}
    |C_{\Xi^0\Xi^0}|\lesssim1.3\times10^{\eminus19}\,\gev\,.
\end{equation}
This bound is comparable to the reach of Eq.~\eqref{eq:CXX_reach} for $\mathrm{BR}_{\sscript{lim}}\sim10^{\eminus7}$, which exceeds it by only a factor of two.

\begin{figure*}[t]
    \centering
    \includegraphics[width=0.98\linewidth]{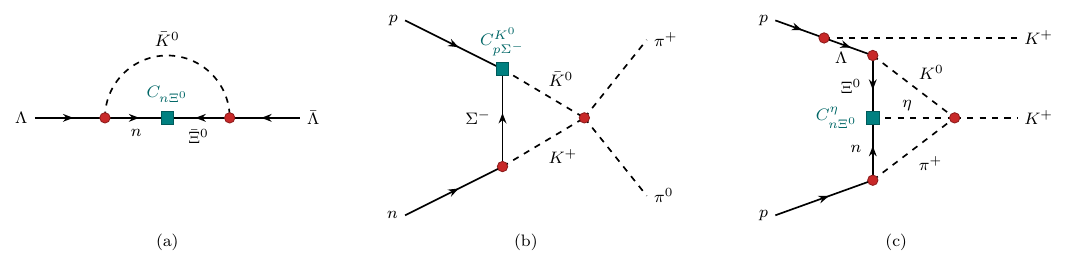}
    \caption{Examples of routes through strong loops in Figs.~\ref{fig:coverage_dS01} and~\ref{fig:coverage_dS2}. (a)~One-loop contribution of $C_{n\Xi^0}$ to $\Lambda-\bar\Lambda$ oscillation: the $\Lambda$ turns into a neutron by emitting a $\bar K^0$, which is reabsorbed after the $|\Delta B|=2$ vertex. (b)~One-loop contribution of $C^{K^0}_{p\Sigma^-}$ to $pn\to\pi^+\pi^0$: the neutron turns into a $\Sigma^-$ by emitting a $K^+$, which rescatters with the $\bar K^0$ from the $|\Delta B|=2$ vertex into the final pions. (c)~Two-loop contribution of $C^\eta_{n\Xi^0}$ to $pp\to K^+K^+$: the protons turn into a $\Xi^0$ and a neutron by emitting a $K^+$, a $K^0$ and a $\pi^+$, and the $K^0$, the $\pi^+$ and the $\eta$ from the $|\Delta B|=2$ vertex merge into the second $K^+$. Squares denote $|\Delta B|=2$ vertices and dots strong vertices.}
    \label{fig:loop_routes}
\end{figure*}

The $|\Delta S|=4$ sector is therefore the only one in which hyperon decays can compete with existing nuclear bounds. Whereas in the sectors $|\Delta S|=1$ to $3$ nuclear probes exceed the reach of hyperon decays by many orders of magnitude, here the kinematic closure of dinucleon decay and the double weak suppression bring the two to a comparable level, and $\Xi^0\to\bar\Lambda\pi^0$ provides the most direct way to explore this sector. A dedicated search for dinucleon decay into three kaons would, however, be particularly promising, since $C_{\Xi^0\Xi^0}$ contributes to this process through a single weak transition~\cite{Aitken:2017wie}.

\subsubsection{$\Omega^{\eminus}$ Decays}

The $\Omega^{\eminus}$ provides a second, independent route into the $|\Delta S|=4$ sector. As a charged parent it cannot oscillate, so its decays into $\bar\Lambda\pi^{\eminus}$, $\bar\Sigma^0\pi^{\eminus}$, $\bar\Sigma^+\pi^0$ and $\bar pK^0$ listed in Table~\ref{tab:modes} proceed only directly, through couplings between the decuplet and the octet that are induced by the same $|\Delta S|=4$ operators as $C_{\Xi^0\Xi^0}$ but involve additional low-energy constants. With momenta between about $390$ and $450\,\mev$, these channels also have a much milder kinematic suppression of the $P$-wave than the octet decays. Their amplitudes require the decuplet extension of Eq.~\eqref{eq:LBchPT}, which is beyond the scope of the present analysis, but they would complement $\Xi^0\to\bar\Lambda\pi^0$ by probing the $|\Delta S|=4$ sector through a different set of couplings.

\section{Global Coverage and Experimental Prospects}
\label{sec:coverage}
Figures~\ref{fig:coverage_dS01}--\ref{fig:coverage_dS34} summarize the coverage of all 100 hadronic couplings of Eq.~\eqref{eq:LBchPT}, the 14 zero-meson couplings $C_{ij}$ and the 86 one-meson couplings $C^h_{ij}$, by the observables considered in this work. For each coupling and observable, they show the existing bound or, for observables that have not yet been searched for, the projected reach. In this section, we describe how these coverage maps are constructed, identify the observables that provide the leading constraints in each strangeness sector, and point out which new searches would improve them.

\subsection{Construction of the Coverage Maps}
\label{sec:construction}
The maps include three classes of observables. The first are baryon--antibaryon oscillations, namely $n-\bar n$ and $\Lambda-\bar\Lambda$, which have been searched for, and $\Xi^0-\bar\Xi^0$, which has not. The second are the octet hyperon decays of Table~\ref{tab:modes}, of which only $\Lambda\to\bar p\pi^+$ has been searched for~\cite{McCracken:2015coa}. We omit the $\Sigma^0$, whose electromagnetic decay $\Sigma^0\to\Lambda\gamma$ leaves any $|\Delta B|=2$ branching ratio unobservably small. The third are dinucleon decays~\cite{Goity:1994dq,Aitken:2017wie,iBeneito:2025mfq,BasiBeneito:2026feb}, comprising the channels with two pions, $K^+K^+$ or $K^+K^-$ in the final state and those that have not been searched for, with a pion or an $\eta$ and a kaon, or three kaons. The former are constrained by dedicated searches at Super-Kamiokande~\cite{Super-Kamiokande:2015jbb,Super-Kamiokande:2014hie} or, for $nn\to\pi^+\pi^-$ and $nn\to K^+K^-$, indirectly by inclusive searches~\cite{Heeck:2019kgr}, which for $nn\to\pi^+\pi^-$ improve on the dedicated search at Fr\'ejus~\cite{Frejus:1991ben}. Observables without an existing limit are marked with a dagger. For dinucleon decays into two mesons, we use the two-body widths and nuclear parameters of Ref.~\cite{BasiBeneito:2026feb}, and for the three-kaon channels the projected reach described below.

A coupling can contribute to a given observable at tree level, through the contact and pole diagrams of Fig.~\ref{fig:topologies}, or only through strong loops and virtual weak transitions. These routes follow a hierarchy of suppression factors relative to a tree-level contribution,
\begin{equation}\label{eq:route_hierarchy}
\begin{aligned}
\underset{\mathcal{O}(1)}{\mathrm{T}}
&>\underset{\mathcal{O}(10^{\eminus2})}{\mathrm{L}}
>\underset{\mathcal{O}(10^{\eminus4})}{\mathrm{L}^2}
>\underset{\mathcal{O}(10^{\eminus7})}{\mathrm{W}}
>\underset{\mathcal{O}(10^{\eminus9})}{\mathrm{LW}}
\\[3pt]
&>\underset{\mathcal{O}(10^{\eminus11})}{\mathrm{L}^2\mathrm{W}}
>\underset{\mathcal{O}(10^{\eminus14})}{\mathrm{W}^2}
>\underset{\mathcal{O}(10^{\eminus16})}{\mathrm{LW}^2}
>\underset{\mathcal{O}(10^{\eminus18})}{\mathrm{L}^2\mathrm{W}^2}\,,
\end{aligned}
\end{equation}
where each virtual weak transition costs a factor $\varepsilon_{\sscript{W}}$, as discussed in Sec.~\ref{sec:independence}, and each strong loop a factor between about $10^{\eminus2}$ and order one, depending on the loop momentum. For concreteness we adopt the naive EFT estimate $1/(16\pi^2)\sim10^{\eminus2}$, so that bounds from loop routes are order-of-magnitude estimates, uncertain by one to two orders of magnitude per loop. Since even two loops at the smallest of these factors lie far above $\varepsilon_{\sscript{W}}$, the leading route contains the smallest number of weak transitions allowed by strangeness, one for each unit that separates the sector of the coupling from that of the observable, and two more only where isospin symmetry or parity forbids the minimal number. For this number of weak transitions, we determine the smallest number of strong loops by enumerating the diagrams built from the leading-order vertices: the strong meson--baryon and four-meson vertices, the weak baryon and meson vertices, and the $|\Delta B|=2$ vertices of Eq.~\eqref{eq:LBchPT}. No coupling requires more than two loops. Figure~\ref{fig:loop_routes} shows three examples, in which the mesons emitted in converting the initial baryons into those of the $|\Delta B|=2$ vertex do not match the final state and must rescatter or be reabsorbed.

Since the strong interaction conserves strangeness, every coupling reaches the dinucleon decays of its own sector through strong vertices alone. Whenever its own sector contains a searched dinucleon channel, as in the sectors $|\Delta S|=0$ and $|\Delta S|=2$, the leading bound on a coupling therefore comes from an observable of that sector, and routes through weak transitions into other sectors are subleading, even where they proceed at tree level.

Oscillations behave differently. For one-meson couplings, strong interactions alone generate only the pseudoscalar structure of Fig.~\ref{fig:loop}, so oscillations require an odd number of parity-violating weak vertices. For $n-\bar n$, these routes give bounds of a few times $10^{\eminus25}\,\gev$ for some $|\Delta S|=1$ couplings, comparable to dinucleon decay, but only of order $10^{\eminus18}\,\gev$ for $|\Delta S|=0$ couplings, which need two weak transitions. For $\Lambda-\bar\Lambda$ and $\Xi^0-\bar\Xi^0$, whose sensitivity is many orders of magnitude lower, they fall below the range of the maps. Zero-meson couplings are not affected, since a loop with two strong axial vertices, as in Fig.~\ref{fig:loop_routes}(a), preserves the scalar structure.

For each coupling and observable, the maps show the leading route, indicated by the glyph of the corresponding cell, and the resulting bound. Where an explicit evaluation is available, the maps use it. Otherwise, we estimate the bound from the tree-level sensitivity of the channel and the suppression factor of the route. These estimates are uncertain at the level of orders of magnitude. Hadronic inputs and, for loop amplitudes, unknown local counterterms can change which observable gives the strongest bound. Cells for which the bound is weaker than $10^{\eminus10}\,\gev$ are shown in grey.

The same criterion applies to observables that have not yet been searched for. For these, the hatched cells show the projected reach through the leading route. For hyperon decays, and for $\Xi^0-\bar\Xi^0$ oscillation through $\Xi^0\to\bar\Lambda\pi^0$, we assume a branching-ratio sensitivity of $10^{\eminus7}$, as estimated for baryon-number-violating hyperon decays at BESIII~\cite{Li:2016tlt}. For dinucleon decays, we follow Ref.~\cite{Aitken:2017wie}, which assumed that channels not yet searched for can be constrained as strongly as $pp\to K^+K^+$, and take $\Gamma_{\sscript{proj}}=10^{\eminus64}\,\gev$, corresponding to nuclear lifetimes of order $10^{32}$~yr. The routes to these channels are determined in the same way as for the searched ones. All bounds assume a single nonvanishing coupling and should be read as bounds on the contribution of each coupling, as discussed in Appendix~\ref{app:one-meson-rank}.

\subsection{Current Constraints}
\label{sec:current}
We first identify the observables that provide the leading existing bounds in each sector and then assess where hyperon decays stand relative to them.

\subsubsection{Dinucleon Decays}
Dinucleon decay provides the strongest existing bound on 96 of the 100 couplings, and $n-\bar n$ oscillation on the remaining four, namely $C_{nn}$, $C_{n\Lambda}$, $C_{n\Sigma^0}$ and $C^\eta_{n\Lambda}$. Among the dinucleon channels, $pp\to K^+K^+$ alone provides the leading bound on 68 couplings, followed by $nn\to\pi^0\pi^0$ for 9, $nn\to K^+K^-$ for 8, $nn\to\pi^+\pi^-$ for 5, $pn\to\pi^+\pi^0$ for 4 and $pp\to\pi^+\pi^+$ for 2. Neither $\Lambda-\bar \Lambda$ oscillation nor any hyperon decay provides the leading bound on any coupling. This extends to all strangeness sectors the observation of Refs.~\cite{iBeneito:2025mfq,BasiBeneito:2026feb} that $n-\bar n$ oscillation, although the most sensitive probe of $C_{nn}$, is not the leading probe of $|\Delta B|=2$ interactions as a whole.

The sectors differ significantly in how strongly they are constrained. In the $|\Delta S|=0$ sector, all eight couplings are bounded below $10^{\eminus28}\,\gev$ by $n-\bar n$ oscillation and by dinucleon decays into two pions or $K^+K^-$, four of them below $10^{\eminus31} \,\gev$ at tree level and four at the level of $10^{ \eminus30} \,\gev$ through strong loops. In the $|\Delta S|=1$ sector, no searched dinucleon channel proceeds at tree level, so that all 24 couplings are bounded only through a single virtual weak transition, at the level of $10^{\eminus27}-10^{\eminus22}\,\gev$. In the $|\Delta S|=2$ sector, $pp\to K^+K^+$ provides the leading bound on all 36 couplings, at tree level for six of them, at one loop for 25 and at two loops for the remaining five, at the level of $10^{\eminus32}-10^{\eminus26}\,\gev$. In the $|\Delta S|=3$ sector, all 24 couplings are bounded by $pp\to K^+K^+$ through a single weak transition, at the level of $10^{\eminus25}-10^{\eminus20}\,\gev$. Finally, all eight couplings of the $|\Delta S|=4$ sector are bounded by $pp\to K^+K^+$ through two weak transitions, at the level of $10^{\eminus19}-10^{\eminus14}\,\gev$, which makes it the least constrained sector. In the absence of dedicated searches, the 56 couplings of the sectors $|\Delta S|=1$, $3$ and $4$ are therefore constrained only through virtual weak transitions.

\subsubsection{Hyperon Decays}
With the single exception of $C_{\Xi^0\Xi^0}$, hyperon decays are not competitive with nuclear probes. The only existing search, the CLAS limit on $\Lambda\to\bar p\pi^+$, bounds $C_{\Lambda\Lambda}$ at the level of $10^{\eminus18}\,\gev$, comparable to $\Lambda-\bar\Lambda$ oscillation but about fourteen orders of magnitude above the bound from $pp\to K^+K^+$. At a branching-ratio sensitivity of $10^{\eminus7}$, the direct decays reach the contact and zero-meson couplings at the level of $10^{\eminus11}-10^{\eminus10}\,\gev$, while the oscillation-induced decays reach $C_{\Lambda\Lambda}$ and $C_{\Xi^0\Xi^0}$ at the level of $10^{\eminus19}-10^{\eminus18}\,\gev$. In the sectors $|\Delta S|=1$ to $3$, these projections lie at least eleven, and typically about fifteen, orders of magnitude above the strongest existing nuclear bound on the same coupling. Only for $C_{\Xi^0\Xi^0}$ do the kinematic closure of dinucleon decay and the double weak suppression bring the reach of $\Xi^0\to\bar\Lambda\pi^0$ to the level of the existing nuclear bound.

The same pattern determines the interpretation of a possible signal. In the sectors $|\Delta S|=1$ to $3$, an observable hyperon signal would be incompatible with nuclear bounds for heavy new physics and would point to new light states or to cancellations between contributions of different sectors. In the $|\Delta S|=4$ sector, by contrast, the nuclear bound of Eq.~\eqref{eq:CXX_nuclear} limits the oscillation-induced rate to $\mathrm{BR}(\Xi^0\to\bar\Lambda\pi^0)\lesssim3\times10^{\eminus8}$, so that a search reaching below this level would probe new territory, and the decay-time distribution of a signal would identify it as $\Xi^0-\bar\Xi^0$ oscillation.

\subsection{Experimental Prospects}
\label{sec:prospects}
Both classes of observables leave room for improvement, through dinucleon channels that have not yet been searched for and through dedicated searches for hyperon decays.

\subsubsection{Dinucleon Decays}
The largest gain in coverage would come from dinucleon decays that have not yet been searched for. The channels in the maps proceed at tree level in the sectors $|\Delta S|=1$ and $3$, and thus avoid the weak suppression that limits the existing bounds. At the projected sensitivity, they would improve the bounds on 56 of the 100 couplings by more than an order of magnitude, namely all couplings of the $|\Delta S|=1$, $3$ and $4$ sectors. In the $|\Delta S|=1$ sector, decays into a kaon and a pion or an $\eta$ would become the leading probe of all 24 couplings, typically by five to eight orders of magnitude. In the $|\Delta S|=3$ sector, decays into three kaons would become the leading probe of all 24 couplings, by five to ten orders of magnitude, and through a single weak transition they would also improve the bounds on all eight couplings of the $|\Delta S|=4$ sector to $10^{\eminus24}-10^{\eminus22}\,\gev$, reaching $C_{\Xi^0\Xi^0}$ at the level of $10^{\eminus24}\,\gev$, far beyond the reach of $\Xi^0\to\bar\Lambda\pi^0$. Searches for dinucleon decays into $K\pi$, $K\eta$ and $KKK$ final states~\cite{Aitken:2017wie,Heeck:2019kgr} are therefore the most effective way to extend the coverage of the strange sectors, in particular of the odd sectors, which no oscillation can probe directly. Unsearched channels not included in the maps also exist in the two sectors that already have tree-level searches, such as $nn\to\pi^0\eta$, $pn\to\pi^+\eta$, $nn\to\eta\eta$, $pn\to K^+\bar K^0$ and $nn\to K^0\bar K^0$ for $|\Delta S|=0$, and $pn\to K^+K^0$ and $nn\to K^0K^0$ for $|\Delta S|=2$. They would constrain at tree level, or with fewer loops, couplings that existing searches reach only through loops, for instance $C^{\eta}_{nn}$ and $C^{K^0}_{n\Lambda}$. The channel $pn\to K^+K^0$ alone would improve the bounds on 17 of the 36 couplings of the $|\Delta S|=2$ sector, mostly those that reach $pp\to K^+K^+$ only through strong loops, by one to four orders of magnitude.

\subsubsection{Hyperon Decays}
Searches for $\Xi^0\to\bar\Lambda\pi^0$ at the level of a few times $10^{\eminus8}$, as required to probe the $|\Delta S|=4$ sector beyond existing nuclear bounds, would require hyperon samples well beyond those currently available, although present samples already allow a first search. At BESIII, hyperon--antihyperon pairs are produced in $J/\psi$ and $\psi(3686)$ decays, with samples of about $10^{10}$ $J/\psi$ and $2.7\times10^9$ $\psi(3686)$ events~\cite{Schonning:2023mge,Li:2016tlt,BESIII:2024lks,BESIII:2021cxx}. Reconstructing the recoiling antihyperon tags the flavor of the hyperon at production, as required to identify oscillation-induced $\Xi^0$ decays, while the known production point allows the decay-time distributions of the direct and oscillation-induced contributions to be separated~\cite{BESIII:2023lkg,BESIII:2024lio,BESIII:2023drj,BESIII:2023str}. The proposed Super Tau-Charm Facility would increase these samples by about two orders of magnitude~\cite{Achasov:2023gey}. For charged initial states, the violation of baryon number is visible in the final state alone: the final state $\bar\Lambda\pi^{\eminus}$ cannot be produced in any Standard Model decay, since the antihyperon $\bar\Xi^+$ decays into $\bar\Lambda\pi^+$, whereas for the $\Xi^0$ the final state $\bar\Lambda\pi^0$ coincides with that of the Standard Model decay of the $\bar\Xi^0$. The decays of $\Xi^{\eminus}$ and $\Omega^{\eminus}$ can therefore also be searched for without tagging, for instance at LHCb, where hyperons are produced in very large numbers~\cite{LHCb:2024wvl}.

\section{Conclusions}
\label{sec:conc}
Experimental information on $|\Delta B|=2$ interactions comes almost entirely from nucleons, and the question of what it implies for interactions involving strange quarks has so far received little attention. In this work, we classified the 100 hadronic couplings of the chiral basis into five sectors according to their strangeness, derived the amplitudes of $|\Delta B|=2$ hyperon decays at leading order in B$\chi$PT, and estimated for every coupling the observable that constrains it most strongly. The outcome is clear: with one notable exception, dinucleon decays remain the most sensitive probes of the strange sectors, even when they reach them only through virtual weak transitions.

For neutral hyperons, the decay into an antibaryon and a meson proceeds dominantly through oscillation into the antihyperon, followed by its ordinary weak decay. This two-step mechanism exceeds the direct contribution by about fifteen orders of magnitude in the branching ratio, so that searches for $\Lambda\to\bar p\pi^+$ and $\Xi^0\to\bar\Lambda\pi^0$ effectively measure the oscillation couplings $C_{\Lambda\Lambda}$ and $C_{\Xi^0\Xi^0}$. The CLAS search thus implies $|C_{\Lambda\Lambda}|<1.0\times10^{\eminus18}\,\gev$, whereas the couplings that enter the direct amplitude are bounded only at the level of $10^{\eminus10}\,\gev$. We also showed that loop corrections with a strong axial vertex generate a pseudoscalar structure, which does not induce oscillation, whereas a parity-violating weak vertex restores the scalar structure, so that neutron--antineutron oscillation reaches every coupling with $|\Delta S|\leq2$, although for most of them far more weakly than dinucleon decays.

In the sectors with one to three strange quarks, hyperon decays cannot compete. For each of the 20 couplings in these sectors that enter the hyperon decays shown in the maps, the strongest nuclear bound in our analysis is at least eleven orders of magnitude tighter than the corresponding hyperon bound or projected reach. The coupling $C^{\pi^-}_{\Lambda p}$ illustrates the gap: CLAS bounds it at the level of $5\times10^{\eminus11}\,\gev$, while $pp\to\pi^+\pi^+$ constrains it to $7\times10^{\eminus25}\,\gev$.

The sector with four strange quarks is the exception. Its couplings reach nuclear processes only at second order in the weak interaction, and the strongest existing bound, $|C_{\Xi^0\Xi^0}|<1.3\times10^{\eminus19}\,\gev$, implies $\mathrm{BR}(\Xi^0\to\bar\Lambda\pi^0)\lesssim3\times10^{\eminus8}$. A search for this decay at the level of a few times $10^{\eminus8}$ would thus probe $C_{\Xi^0\Xi^0}$ as sensitively as all existing nuclear data, which no other hyperon decay can achieve.

Across all sectors, the leading bounds come almost entirely from dinucleon decays and neutron--antineutron oscillation, with $pp\to K^+K^+$ alone providing the strongest constraint on 68 of the 100 couplings. These bounds range from $10^{\eminus33}\,\gev$ for couplings without strange quarks to $10^{\eminus19}-10^{\eminus14}\,\gev$ in the sector with four. Dinucleon channels that have not been searched for would change this picture substantially. Final states with a kaon and a pion or an $\eta$ would improve the bounds on all 24 couplings with one strange quark by five to eight orders of magnitude, and $pn\to K^+K^0$, not shown in the maps, would improve 17 of the 36 couplings with two. Final states with three kaons would become the leading probe of every coupling with three or four strange quarks, reaching $C_{\Xi^0\Xi^0}$ at the level of $10^{\eminus24}\,\gev$, far beyond any foreseeable hyperon search.

These results suggest several directions for future studies. The suppression of loop and weak-transition routes was estimated here at the level of orders of magnitude, and an explicit calculation of the dominant contributions would turn the bounds that rely on them into quantitative ones. The bounds were also obtained by switching on one coupling at a time. As shown in Appendix~\ref{app:one-meson-rank}, although the 13 one-meson couplings that enter hyperon decays are linearly independent, the full set of 86 one-meson couplings obeys 35 sum rules, which prevent any of them from being switched on in isolation. A global analysis in which all couplings of a given sector are varied simultaneously, subject to these sum rules, would determine how much room cancellations leave. In such an analysis, hyperon decays are not redundant. They are experimentally clean, their amplitudes follow at leading order in B$\chi$PT without the nuclear uncertainties associated with dinucleon decay rates, and they probe combinations of couplings different from those of the few searched nuclear channels, so that they may lift flat directions left by the latter, as combining several modes does in nucleon decay~\cite{Beneito:2023xbk}. The unsearched dinucleon channels, in particular those with three kaons, call for a treatment of nuclear effects at the level already available for nucleon final states, and for dedicated sensitivity studies at Super-Kamiokande, Hyper-Kamiokande and DUNE, as well as for the inclusive searches recently proposed for neutrino telescopes~\cite{Hostert:2026xbt}, which would bound them all at once. Finally, tagged $\Xi^0$ samples from $J/\psi$ decays at BESIII allow a first search for $\Xi^0\to\bar\Lambda\pi^0$, and the much larger samples of a future Super Tau-Charm Facility could reach the level of $10^{\eminus8}$, where a hyperon search would compete with nuclear probes of $|\Delta B|=2$ interactions.

\section*{Acknowledgments}
The work of ABB was funded by the grant CIACIF/2021/061 of the “Generalitat Valenciana” and also by the Spanish “Agencia Estatal de Investigaci\'on” through MICIN/AEI/10.13039/501100011033. SF acknowledges the financial support from the Slovenian Research Agency (research core funding No. P1-0035 and N1-0321). The work of AP was supported by MCIU/AEI/10.13039/501100011033 (grants CEX2023-001292-S and PID2023-146220NB-I00). AP is grateful to the Jo\v{z}ef Stefan Institute in Ljubljana for its warm hospitality during the final stages of this work. AAP was supported in part by the U.S. Department of Energy grant DE-SC0024357 and by the U.S. National Science Foundation grant PHY-2609993.

\appendix
\section{Sum Rules Among One-Meson Couplings}
\label{app:one-meson-rank}
In the main text we treat the one-meson couplings $C^h_{ij}$ of Table~\ref{tab:modes} as independent parameters. Since they all descend from the same Wilson coefficients through Eq.~\eqref{eq:matching}, this need not be the case. In this appendix we determine how many of them are independent, which relations connect the others, and whether these relations constrain the couplings that enter hyperon decays.

Charge conservation allows 88 one-meson flavor structures $(\bar B^c_iB_j)\,\pi_h$~\cite{BasiBeneito:2026feb}. Two of them, $(\bar n^cn)K^0$ and $(\bar\Xi^{0c}\,\Xi^0)\bar K^0$, would require $n_s=-1$ and $n_s=5$, which Eq.~\eqref{eq:sectors} forbids, so they vanish identically. This leaves 86 couplings, generated by fewer independent parameters than there are couplings. They therefore obey linear relations that hold for any values of the Wilson coefficients, which we refer to as sum rules.

The problem simplifies for two reasons. First, each chiral representation $R$ of Ref.~\cite{BasiBeneito:2026feb} comes with a parity partner $R_P$, obtained by exchanging left- and right-handed quarks. The partner is realized by the same baryon bilinears and the same LECs, with $\xi$ replaced by $\xi^\dagger$. Since $\xi=\exp(i\pi/f_\pi)$, this replacement leaves the terms without mesons unchanged and flips the sign of the terms with one meson. The zero-meson couplings $C_{ij}$ therefore depend only on the sums $\cC_R+\cC_{R_P}$, and the one-meson couplings $C^h_{ij}$ only on the differences $\cC_R-\cC_{R_P}$, so the latter can be studied on their own. Second, couplings in different strangeness sectors depend on different Wilson coefficients (Sec.~\ref{sec:independence}), so each sector can be treated separately.

Within the sector $|\Delta S|=n_s$, we collect the one-meson couplings in a vector $\mathbf c_{n_s}$ and the corresponding differences $\cC_R-\cC_{R_P}$ in a vector $\mathbf w_{n_s}$. Equation~\eqref{eq:matching} then takes the form
\begin{equation}\label{eq:one-meson-map}
\mathbf c_{n_s}=M_{n_s}\,\mathbf w_{n_s}\,,\qquad M_{n_s}=\sum_r\alpha_r\,T_r\,,
\end{equation}
where the LECs $\alpha_r$ multiply numerical flavor matrices $T_r$. For generic values of the LECs, the rank of $M_{n_s}$ gives the number of couplings that can be chosen freely by varying the Wilson coefficients, and its deficit with respect to the number of couplings gives the number of sum rules. Each sum rule corresponds to a vector $v$ with $v^\intercal M_{n_s}=0$, so that $v^\intercal\mathbf c_{n_s}=0$ for any Wilson coefficients. If $v^\intercal T_r=0$ for every $r$ separately, the sum rule holds with the same coefficients for any values of the LECs, and we call it LEC-independent. Otherwise its coefficients depend on the LECs, and we call it LEC-dependent. The former are more robust, since they do not rely on poorly known hadronic constants.

\begin{table}[t]
\centering
\renewcommand{\arraystretch}{1.35}
\setlength{\tabcolsep}{5.0pt}
{\scalebox{0.935}{
\begin{tabular}{l ccccc c}
\toprule
\multirow{2}{*}{\textbf{Quantity}}
& \multicolumn{5}{c}{$\boldsymbol{|\Delta S|}$} & \\
\cmidrule(lr){2-6}
 & $\boldsymbol{0}$ & $\boldsymbol{1}$ & $\boldsymbol{2}$ & $\boldsymbol{3}$ & $\boldsymbol{4}$ & \textbf{Total}\\
\midrule
One-meson couplings & 7 & 21 & 30 & 21 & 7 & 86\\
Wilson-coefficient components & 6 & 15 & 24 & 15 & 6 & 66\\
Rank of $M_{n_s}$ & 4 & 12 & 19 & 12 & 4 & 51\\
\noalign{\vskip 2pt}\cdashline{1-7}[.4pt/2pt]\noalign{\vskip 3pt}
Sum rules (LEC-independent) & 3 & 7 & 8 & 7 & 3 & 28\\
Sum rules (LEC-dependent) & 0 & 2 & 3 & 2 & 0 & 7\\
\bottomrule
\end{tabular}
}}
\caption{Counting of the one-meson couplings $C^h_{ij}$ in each strangeness sector. The rows give the number of nonvanishing couplings, the number of Wilson-coefficient components on which they depend, and the number of couplings that can be chosen freely, given by the rank of the matrix $M_{n_s}$ of Eq.~\eqref{eq:one-meson-map} for generic values of the LECs. The difference between the first and third rows is the number of sum rules, which are split into those that hold for any values of the LECs and those that do not.}
\label{tab:one-meson-rank}
\end{table}

The outcome is summarized in Table~\ref{tab:one-meson-rank}. The 72 Wilson-coefficient components of Ref.~\cite{BasiBeneito:2026feb} can generate at most 72 independent couplings, and two effects reduce this number further. First, six of them never generate a one-meson coupling at this order, because their realizations contain no term with exactly one meson. Second, the map of Eq.~\eqref{eq:one-meson-map} is covariant under $\SU(3)_{\sscript V}$, so each irreducible representation can appear in its image at most as often as it appears both among the remaining 66 components and among the one-meson flavor structures, which span $\mathrm{Sym}^2(\rep8)\otimes\rep8$. This removes the $\rep{28}$, which has no counterpart among the couplings, as well as one of the two singlets and one of the four $\rep{27}$. As a result, only 51 of the 86 couplings can be chosen freely, and the couplings obey 35 sum rules. Of these, 28 are LEC-independent. The other seven depend on the LECs: three, one in each of the sectors $|\Delta S|=1$, $2$ and $3$, depend only on the ratio of the two LECs of the representation $\mathbf{15}_R\otimes\overline{\mathbf 3}_L$, and four, one each in the sectors $|\Delta S|=1$ and $3$ and two in $|\Delta S|=2$, involve the LECs of several representations.

The $|\Delta S|=0$ sector provides the simplest example. Of its seven one-meson couplings, only four can be chosen freely. Taking these to be $C^{\pi^0}_{nn}$, $C^\eta_{nn}$, $C^{\pi^-}_{np}$ and $C^{K^0}_{n\Sigma^0}$, the remaining three are fixed by the LEC-independent sum rules
\begin{align}
C^{K^+}_{n\Sigma^-}&=-\frac{C^{\pi^0}_{nn}}{\sqrt2}-\sqrt{\frac32}\,C^\eta_{nn}\,,
\label{eq:one-meson-zero-a}\\[3pt]
C^{K^0}_{n\Lambda}&=\frac{C^{\pi^0}_{nn}+C^{K^0}_{n\Sigma^0}}{\sqrt3}-C^\eta_{nn}\,,
\label{eq:one-meson-zero-b}\\[3pt]
C^{K^0}_{p\Sigma^-}&=-\frac{C^{\pi^0}_{nn}}{\sqrt2}+\sqrt{\frac32}\,C^\eta_{nn}-C^{\pi^-}_{np}-\sqrt2\,C^{K^0}_{n\Sigma^0}\,.
\label{eq:one-meson-zero-c}
\end{align}
A coupling of the $nn$ pair to a $\pi^0$, for instance, cannot appear alone. By Eq.~\eqref{eq:one-meson-zero-a}, it comes with a coupling of the $n\Sigma^-$ pair to a $K^+$, unless it is compensated by an $\eta$ coupling with $C^\eta_{nn}=-C^{\pi^0}_{nn}/\sqrt3$.

Some of the sum rules follow from isospin alone, and the pion couplings of the $|\Delta S|=4$ sector provide the simplest case. The operators of this sector annihilate two up and four strange quarks and therefore carry isospin one. The bilinear of two $\Xi$ fields is symmetric under their exchange, so the $\Xi\Xi$ pair also has isospin one, as does the pion. Requiring the pair and the pion to combine into total isospin one fixes the relative size of the two charge states,
\begin{equation}\label{eq:one-meson-xixi}
C^{\pi^+}_{\Xi^0\Xi^-}=-\sqrt2\,C^{\pi^0}_{\Xi^0\Xi^0}\,.
\end{equation}

\begin{figure*}[t]
\centering
\includegraphics[width=\linewidth]{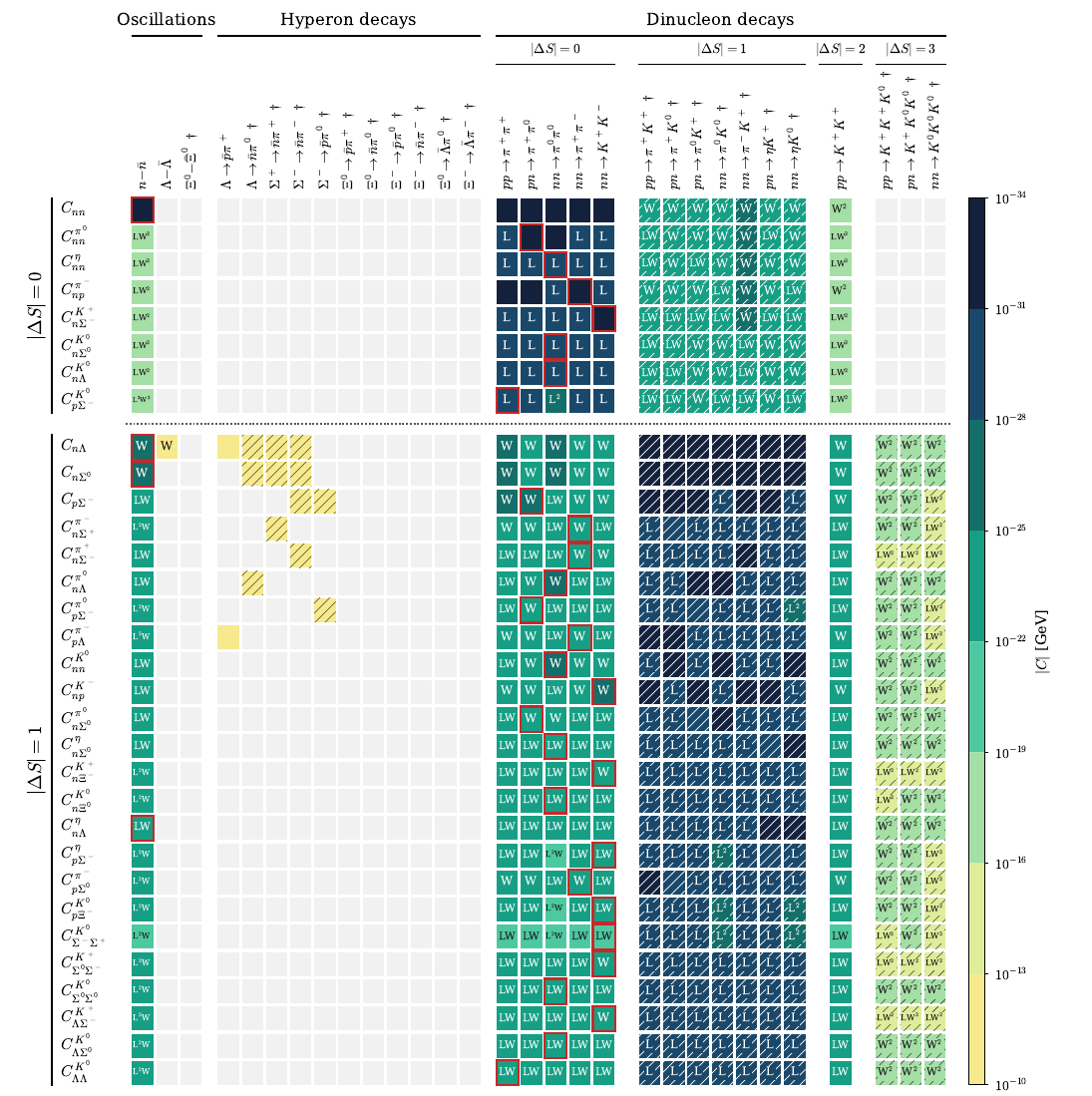}
\caption{Coverage of the $|\Delta S|=0$ and $|\Delta S|=1$ couplings. Each cell shows the bound on $|C|$ that the observable in the column places on the coupling in the row, through its dominant route. Cells without a label correspond to tree-level routes, while $\mathrm L$, $\mathrm L^2$, $\mathrm W$, $\mathrm W^2$ and their combinations indicate the loop and weak-transition suppressions involved. A red frame marks the strongest existing bound on each coupling. Hatched cells are projections for channels without an existing limit, marked with a dagger. For one-meson couplings, strong interactions alone generate only a pseudoscalar structure, which does not induce oscillation, and the oscillation cells show the leading route with an odd number of parity-violating weak vertices. We work in the isospin limit and retain at most two loops and at most two $|\Delta S|=1$ weak insertions. Grey cells indicate that no contribution arises within this truncation or that the resulting bound is weaker than $10^{\eminus10}\,\gev$. See Sec.~\ref{sec:coverage} for details.}
\label{fig:coverage_dS01}
\end{figure*}

\begin{figure*}[t]
\centering
\includegraphics[width=\linewidth]{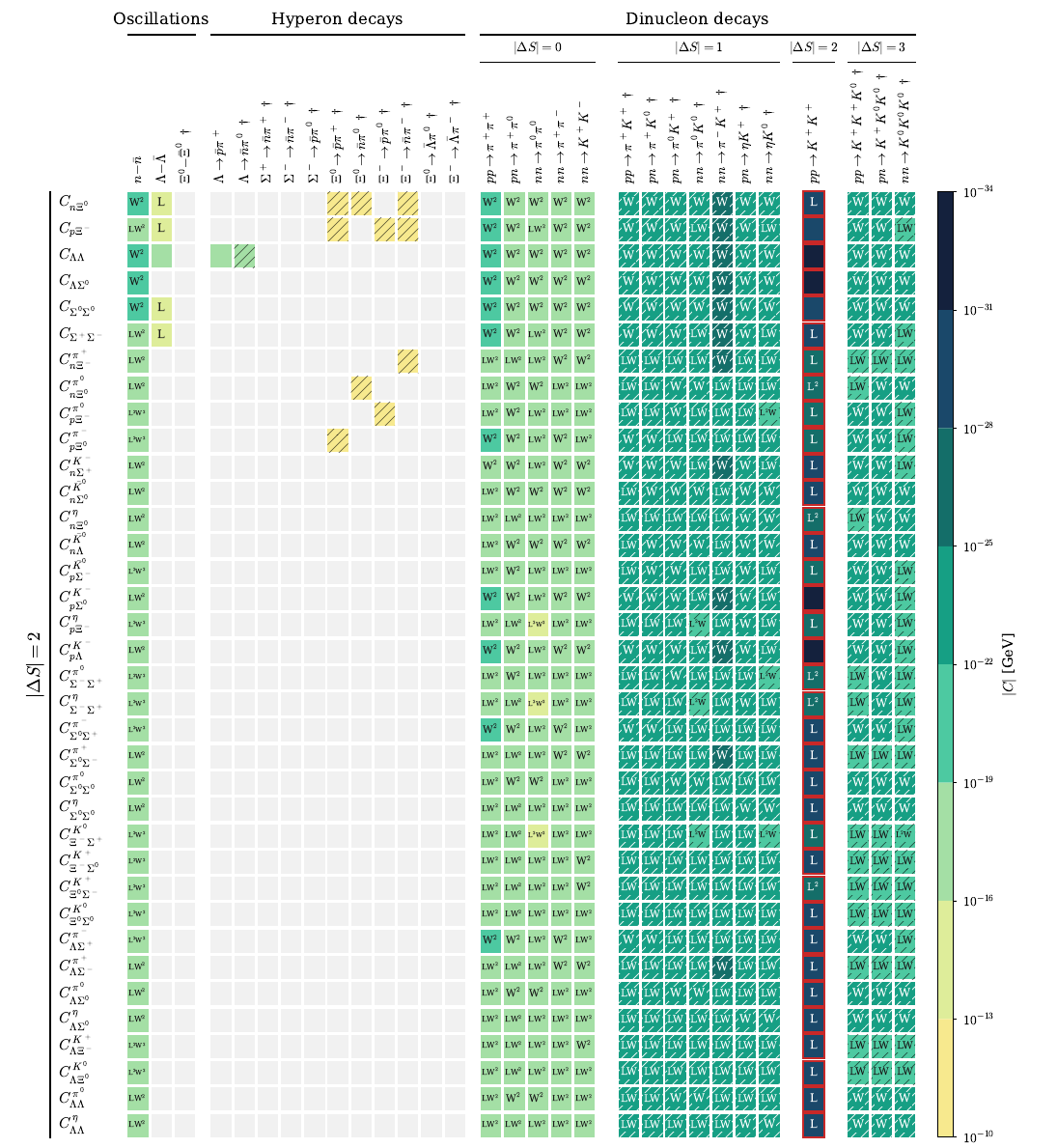}
\caption{Same as Fig.~\ref{fig:coverage_dS01}, for the $|\Delta S|=2$ couplings.}
\label{fig:coverage_dS2}
\end{figure*}

\begin{figure*}[t]
\centering
\includegraphics[width=\linewidth]{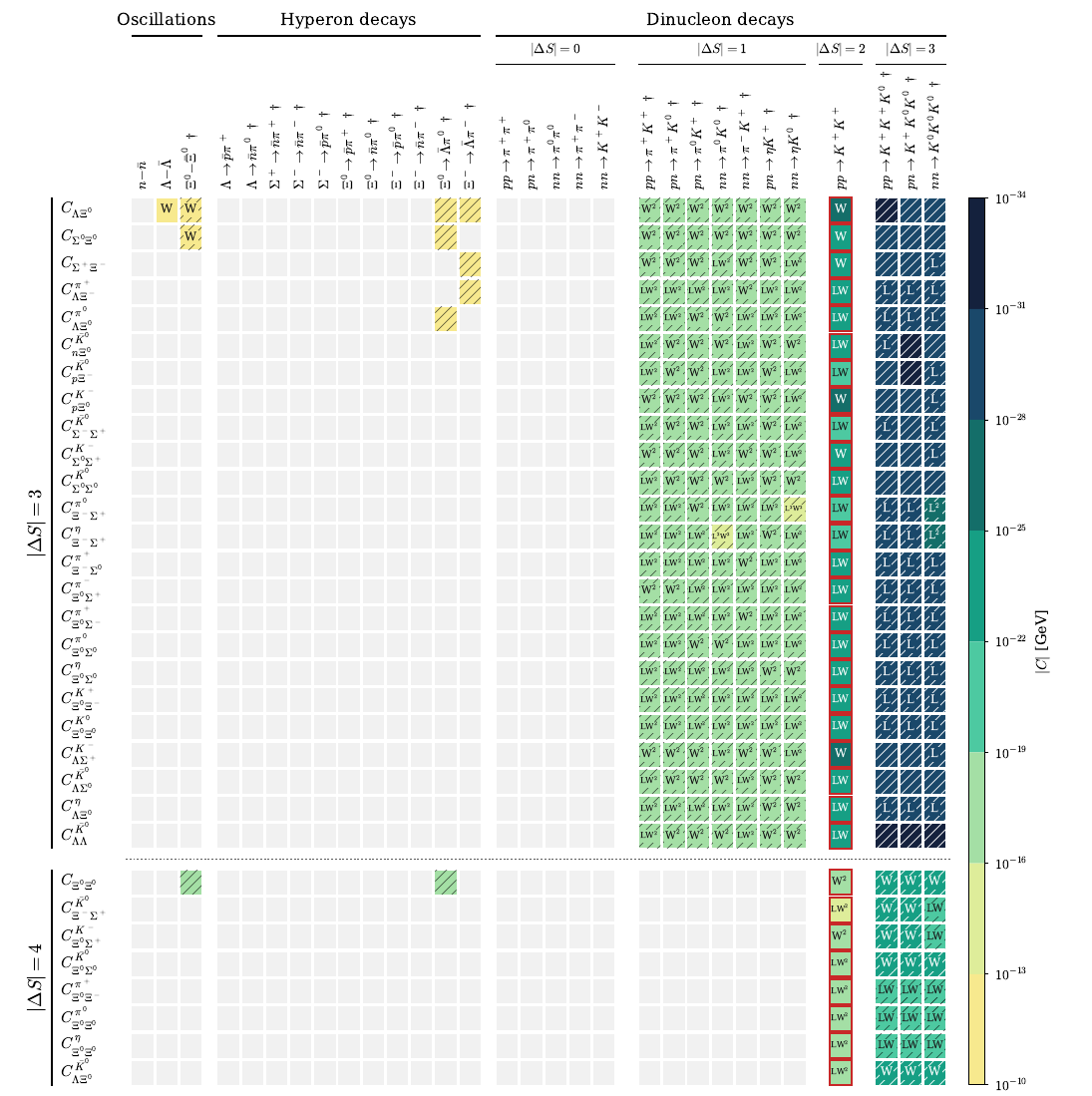}
\caption{Same as Fig.~\ref{fig:coverage_dS01}, for the $|\Delta S|=3$ and $|\Delta S|=4$ couplings.}
\label{fig:coverage_dS34}
\end{figure*}

These relations have two consequences for this work. First, the 13 couplings that enter the hyperon decays of Table~\ref{tab:modes} are not related to each other by any sum rule. Keeping only their rows of $M_{n_s}$, the rank is 7, 4 and 2 in the sectors $|\Delta S|=1$, $2$ and $3$, equal to the number of couplings in each. Any set of values of these 13 couplings can therefore be produced by suitable Wilson coefficients, at the price of nonzero values for some of the couplings that do not enter hyperon decays. This justifies treating them as independent parameters in Secs.~\ref{sec:hyperon_decays} and~\ref{sec:pheno}. Second, no one-meson coupling can be switched on by itself, since every coupling enters at least one LEC-independent sum rule. The bounds of Figs.~\ref{fig:coverage_dS01}--\ref{fig:coverage_dS34}, obtained by switching on one coupling at a time, should therefore be read as bounds on the contribution of each coupling, assuming no cancellations with the couplings that necessarily accompany it.

Finally, the pole contributions of Eq.~\eqref{eq:ab_master} involve the zero-meson couplings $C_{ij}$, which depend on the sums $\cC_R+\cC_{R_P}$ rather than on the differences. None of the sum rules above restricts them, so they can be varied independently of the one-meson couplings, provided the Wilson coefficients of the two parity partners are independent.


\clearpage
\bibliographystyle{JHEP}
\bibliography{main}

\end{document}